\documentclass[preprints,review,accept]{mdpi}

\usepackage{pgfplots}
\pgfplotsset{compat=1.17}
\usetikzlibrary{arrows.meta,positioning,calc,patterns}
\definecolor{cA}{HTML}{648FFF}
\definecolor{cB}{HTML}{785EF0}
\definecolor{cC}{HTML}{DC267F}
\definecolor{cD}{HTML}{FE6100}
\definecolor{cE}{HTML}{FFB000}

\firstpage{1}
\pubvolume{1}
\issuenum{1}
\articlenumber{0}
\pubyear{2026}
\copyrightyear{2026}
\datereceived{ }
\daterevised{ }
\dateaccepted{ }
\datepublished{ }

\Title{Vibration-Based Condition Monitoring of Rotating Blades in Aero-Engines: A Review}

\Author{Gabriele Dessena \orcidA{}}

\AuthorNames{Gabriele Dessena}

\address[1]{%
Department of Aerospace Engineering, Universidad Carlos III de Madrid, 28911 Legan\'es, Spain; \href{mailto:gdessena@ing.uc3m.es}{gdessena@ing.uc3m.es}}

\corres{Correspondence: \href{mailto:gdessena@ing.uc3m.es}{gdessena@ing.uc3m.es}}

\abstract{Rotating blades in aero-engines are exposed to vibration that can lead to high cycle fatigue, and monitoring them in operation depends on a sequence that links the phenomenon, the sensor, the processing, and the diagnosis. Existing reviews cover parts of this, usually blade tip timing (BTT) or turbine blade inspection. This work presents a structured critical review of the whole sequence for fan, compressor, and turbine blades, extended to propellers and to the rotors of unmanned aircraft. From a corpus of 384 records, 233 works were read in full, and each original work was classified by the highest test level reached. In most rig tests, BTT agrees with strain gauges in frequency to within about 1\% with the best method or layout of each study, whereas amplitude agrees less well. Small damage, up to about 25\% of the section, shifts blade frequencies by up to about 2\%, which is of the order of the differences between healthy blades, so each blade must be tracked against its own baseline. The repeatability of that baseline is seldom reported. Of 194 original works, at least five contain data recorded in service, all from steam or industrial gas turbines. Data-driven studies rarely test on unseen blades. Recommendations are given on reporting, shared data, and tests under engine conditions.}


\begin{document}

\section{Introduction}\label{sec:intro}

Rotating blades in aero-engines vibrate under wakes, inlet distortion, and self-excited flow, and the resulting stresses can initiate fatigue cracks at high cycle counts \cite{srinivasan1997flutter,nicholas1999critical}. A 1998 estimate of the United States Air Force attributed about 55\% of the most severe safety mishaps of fighter engines, and 30\% of all jet engine maintenance costs, to high cycle fatigue (HCF) \cite{castanier2006modeling}. At a blade frequency of 1 kHz, 10\textsuperscript{9} cycles accumulate in nearly 300 hours, and a crack that has reached a detectable size leaves only a very small part of the life for propagation \cite{nicholas1999critical}. Inspection at fixed intervals is therefore a weak defence against HCF, which motivates the measurement of blade vibration while the machine runs.

Measurement on a rotor is constrained by access, temperature, and data rate. Strain gauges measure strain on the blade itself, from which stress is derived, but they cover few blades, alter the blade and the flow, and have a short life \cite{russhard2015rise}. Blade tip timing (BTT) derives the motion of every blade from the arrival times of the tips at casing probes, at the cost of severe undersampling \cite{li2023measurement,heath1998survey}. Accelerometers on the casing are already fitted to engines, although their on-board use in earlier systems was mostly limited to the comparison of average amplitudes with limits \cite{volponi2014gas}. Each sensor observes a different quantity, and none of them measures damage. Its diagnostic value consequently depends on the whole sequence that links the vibration phenomenon, the sensor, the processing, and the damage model.

Existing reviews cover parts of this sequence, as summarised in \cref{tab:reviews}. The reviews of BTT treat probes and algorithms in depth \cite{wang2026blade,chen2021comprehensive,li2023measurement,heath1998survey}, and the most recent one on blade tip monitoring is organised around flutter, surge, and rubbing \cite{wang2026review}. They leave out prognosis, propellers, and certification. Reviews of turbine blades concentrate on hot parts, inspection, and power generation \cite{mevissen2019review,abdelrhman2012review,abdelrhman2014condition,almomani2026comprehensive}. The surveys of mistuning \cite{castanier2006modeling,munachi2026probabilistic}, of cracked blades \cite{ma2023review}, and of rotating blade dynamics \cite{zhang2024survey} concern models rather than what a sensor on an engine can observe. Engine health management has been reviewed mainly from the gas path \cite{volponi2014gas,fentaye2019review}. Reviews of electric and unmanned propulsion remain at motor or vehicle level \cite{milfont2025fault,puchalski2022uav}, or are limited to the acoustic monitoring of small propulsion units \cite{ali2026acoustic}. \cref{tab:reviews} lists the reviews that treat blades, tip sensing, or propulsors directly, together with one on engine health management.

\begin{table}[!htp]
\caption{Coverage of existing reviews and of this work. Y: treated in depth; P: treated in part or cursorily; N: absent. Oth.: other vibration sensing; Proc.: signal processing; Diag.: damage diagnosis; Prog.: prognosis; Prop.: propellers; Cert.: certification; Data: datasets; Search: literature search reported.\label{tab:reviews}}
\footnotesize
\setlength{\tabcolsep}{3pt}
\begin{tabularx}{\textwidth}{@{}>{\raggedright\arraybackslash}m{4.3cm}>{\raggedright\arraybackslash}Xccccccccc@{}}
\toprule
\textbf{Review} & \textbf{Object} & \textbf{BTT} & \textbf{Oth.} & \textbf{Proc.} & \textbf{Diag.} & \textbf{Prog.} & \textbf{Prop.} & \textbf{Cert.} & \textbf{Data} & \textbf{Search}\\
\midrule
Heath and Imregun, 1998 \cite{heath1998survey} & Turbomachinery blades & Y & N & Y & N & N & N & N & N & N\\
Castanier and Pierre, 2006 \cite{castanier2006modeling} & Mistuned bladed discs & N & N & N & P & N & N & N & N & N\\
Abdelrhman et al., 2012 \cite{abdelrhman2012review} & Turbine blades & P & Y & P & Y & N & N & N & N & N\\
Abdelrhman et al., 2014 \cite{abdelrhman2014condition} & Turbomachinery blades & P & Y & Y & Y & N & N & N & N & N\\
Volponi, 2014 \cite{volponi2014gas} & Aero-engine, gas path & P & P & P & P & Y & N & P & N & N\\
Mevissen and Meo, 2019 \cite{mevissen2019review} & Turbine hot parts & P & Y & N & Y & N & N & N & N & N\\
Yu et al., 2020 \cite{yu2020review} & Tip clearance & P & N & P & N & N & N & N & N & N\\
Chen et al., 2021 \cite{chen2021comprehensive} & Gas turbine blades & Y & N & Y & Y & N & N & N & P & P\\
Ma et al., 2023 \cite{ma2023review} & Cracked blade models & P & N & N & P & N & N & N & N & N\\
Li et al., 2023 \cite{li2023measurement} & BTT tutorial & Y & N & Y & P & N & N & N & N & N\\
Zhang et al., 2024 \cite{zhang2024survey} & Aero-engine blade dynamics & N & N & N & N & N & N & N & P & N\\
Milfont et al., 2025 \cite{milfont2025fault} & Electric propulsion & P & P & P & P & N & P & N & P & N\\
Wang et al., 2026 \cite{wang2026blade} & Aero-engine blades & Y & N & Y & Y & N & N & N & N & P\\
Wang and Liu, 2026 \cite{wang2026review} & Aero-engine blade tip & Y & P & Y & P & N & N & N & P & N\\
Almomani et al., 2026 \cite{almomani2026comprehensive} & Gas and steam turbine blades & P & Y & P & Y & P & N & N & N & Y\\
Ali et al., 2026 \cite{ali2026acoustic} & Small unmanned aircraft, acoustic & N & P & Y & Y & N & Y & N & P & Y\\
\midrule
This review & Aero-engine blades and propulsors & Y & Y & Y & Y & Y & Y & Y & Y & Y\\
\bottomrule
\end{tabularx}
\end{table}

However, none of the reviews in \cref{tab:reviews} covers the full path from the vibration phenomenon to the maturity of the evidence for aero-engine blades, or sets propellers and open rotors against it. The separation has a practical consequence. The accuracy of an algorithm is usually reported without the size of the damage effect it must resolve, and the sensitivity to damage is reported without the scatter that masks it. This review addresses the following question: what can vibration measurements establish about the condition of rotating aero-engine blades, and how far has each claim been demonstrated beyond simulation and a controlled laboratory setting?

The contributions of this work are:
\begin{itemize}
\item A critical synthesis of the monitoring sequence for fan, compressor, and turbine blades, organised by phenomenon, sensor, processing, diagnosis, and maturity;
\item A comparison of the frequency shifts reported for blade damage with the errors and natural scatter that limit their detection;
\item A classification of the evidence by the highest test level reached, from simulation to service;
\item An assessment of propellers, open rotors, and the rotors of unmanned aerial vehicles (UAVs) against the same stages;
\item A set of recommendations on validation, data, and certification.
\end{itemize}

The remainder of this paper is organised as follows. \cref{sec:method} describes the literature search, and \cref{sec:phen} relates blade vibration phenomena to monitoring. Sensing, signal processing, and diagnosis are treated in \cref{sec:sensing,sec:proc,sec:diag}, and propellers and other open propulsors in \cref{sec:prop}. Validation, test cases, data, and certification are reviewed in \cref{sec:valid}. The findings are discussed in \cref{sec:disc}, and the conclusions are drawn in \cref{sec:conc}.

\section{Review Methodology}\label{sec:method}

This work is a structured critical review, rather than a systematic review in the strict sense. The question stated in \cref{sec:intro} was divided into the stages of the monitoring sequence, and each stage was searched separately. 

Fifteen search strings were applied to titles and abstracts in OpenAlex for the period from January 2010 to December 2026. They combined blade and engine terms with BTT, casing and shaft vibration, mistuning, flutter, cracks, foreign object damage (FOD), engine health monitoring, machine learning (ML), digital twins, propellers, modal identification, tip clearance, forced response, acoustics, and reviews. Up to 400 records were retrieved for each string, in order of citation count. This limit truncated seven strings, most of all the one on BTT, which returned 8388 records. Five further OpenAlex strings targeted propellers, telemetry, flutter, datasets, and shaft vibration. Crossref was used to look up 77 works already known to be relevant, including works published before 2010. It was also searched with 18 queries for reviews published from 2019 and 25 queries for articles published from 2024. Three Google Scholar strings completed the search, with the first 30 results of each screened.

\begin{figure}[!htp]
\centering
\begin{tikzpicture}[every node/.append style={font=\small},b/.style={draw=cB,thick,rounded corners=2pt,align=center,text width=6.2cm,minimum height=0.95cm,inner sep=4pt},s/.style={draw=cD,thick,rounded corners=2pt,align=left,text width=6.2cm,inner sep=4pt},a/.style={-{Stealth},thick},node distance=0.55cm]
\node[b](1){OpenAlex, 15 main strings\\5277 records retrieved};
\node[b,below=of 1](2){Unique records\\4507};
\node[b,below=1.0cm of 2](3){Ranked, title and abstract screened\\2399};
\node[b,below=of 3](4){Selected from the main strings\\169};
\node[b,below=1.0cm of 4](5){Corpus\\384};
\node[b,below=of 5](6){Full text obtained\\345};
\node[b,below=of 6](7){Shortlisted by relevance and read in full\\233};
\node[b,below=of 7,fill=cA!18](8){Works cited in this review\\221};
\foreach \i/\j in {1/2,2/3,3/4,4/5,5/6,6/7,7/8}\draw[a](\i)--(\j);
\node[s,right=0.9cm of $(2)!0.5!(3)$,anchor=west,xshift=3.1cm](x){Removed by rule: 2108\\wind, hydraulic, or marine: 932\\no blade term: 756; unverifiable data: 226\\other domain: 141; not vibration: 53};
\draw[a,cD]($(2.south)!0.5!(3.north)$)--(x.west);
\node[s,draw=cA,right=0.9cm of $(4)!0.5!(5)$,anchor=west,xshift=3.1cm](y){Added: 215\\targeted strings and look-ups: 120\\Crossref searches: 77; Google Scholar: 13\\check of the text: 5};
\draw[a,cA](y.west)--($(4.south)!0.5!(5.north)$);
\node[s,anchor=west](z) at (x.west|-6){Not obtained: 39};
\draw[a,cD](6.east)--(z.west);
\end{tikzpicture}
\caption{Selection of the literature. The number of records is given at each step.\label{fig:flow}}
\end{figure}
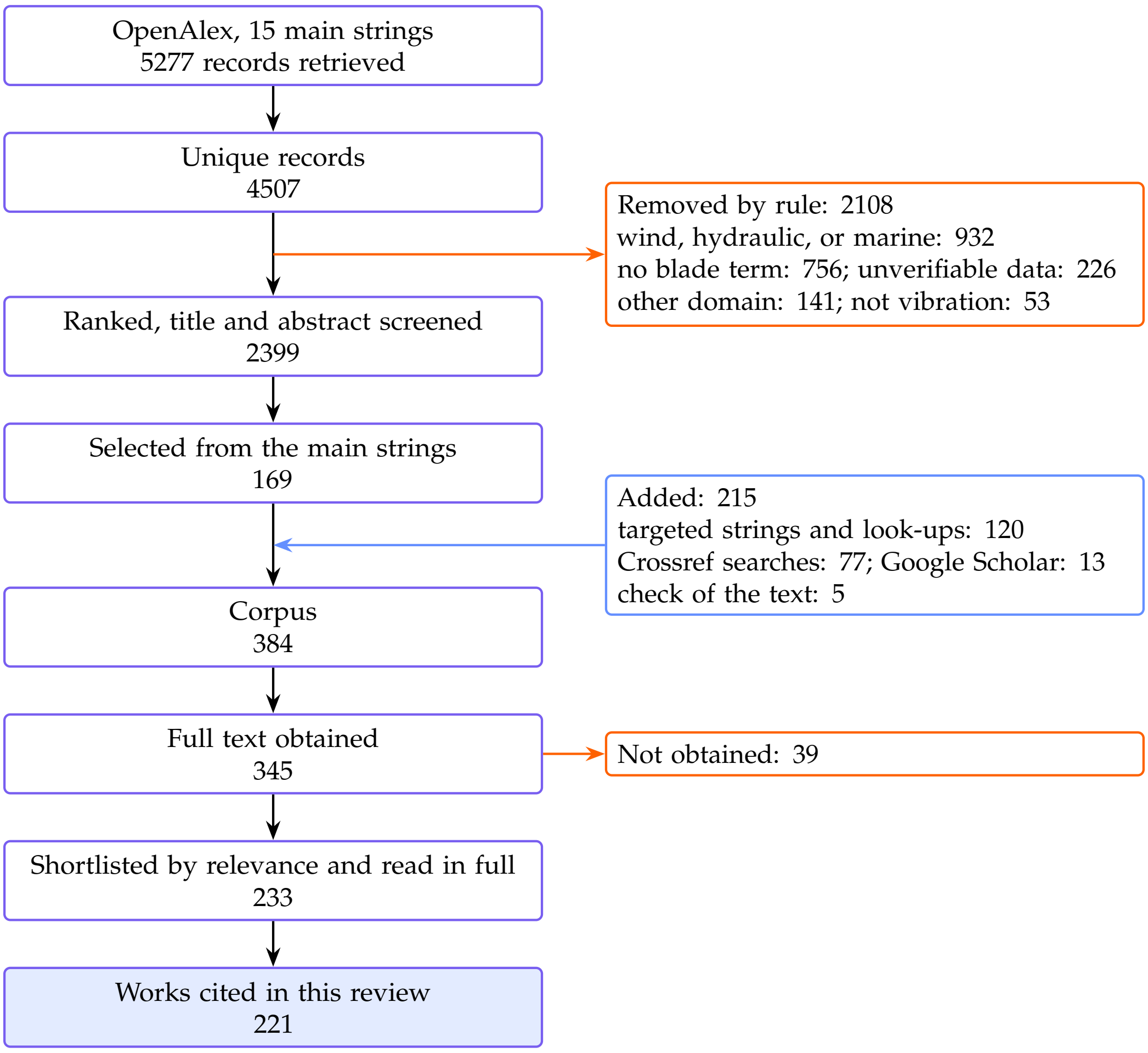

\Cref{fig:flow} shows the selection. Rule-based screening removed 2108 of the 4507 unique records. The reasons were wind, hydraulic, or marine machines (932), no blade term (756), unverifiable publication data (226), another domain (141), and no relation to vibration (53). The remaining 2399 records were ranked by relevance, and titles and abstracts led to 169 selections. The targeted strings and the look-ups added 120 records, the Crossref searches 77, and Google Scholar 13. Five further works were added to support the arguments of this work, raising the corpus to 384 records. Full texts were obtained for 345 records. Of these, 233 were shortlisted by relevance to each stage and read in full. Of the works read, 221 support the present text together with five regulatory documents and one dataset. All search strings are listed in \cref{app:strings}.

A record was included if it measured, processed, modelled, or diagnosed the vibration of rotating blades in aero-engines, propellers, open rotors, or UAV rotors. Machines with transferable physics or methods, such as industrial compressors and steam turbines, were also admitted. Works on wind turbines and helicopter rotors were excluded, as were works confined to the gas path unless they define data or methods used later in this text. The vibration health monitoring of helicopters is a field of its own, with separate certification guidance \cite{cs29}. For each paper read, the object, the sensors, the data, the reference used for validation, the numerical findings, and the maturity were recorded. For studies based on ML, the division between training and test data was also recorded. The 233 works comprise 194 original works and 39 reviews or overviews. Each original work was assigned to the highest level at which it shows its own data. The levels are simulation, bench or spin rig, component rig, engine, and service. Engine means a ground test or an engine-level bench, and service means data recorded on a machine in operation. Flight tests of aircraft and UAVs form a separate class that is not ranked against the others.

\section{Blade Vibration Phenomena and Their Consequences for Monitoring}\label{sec:phen}

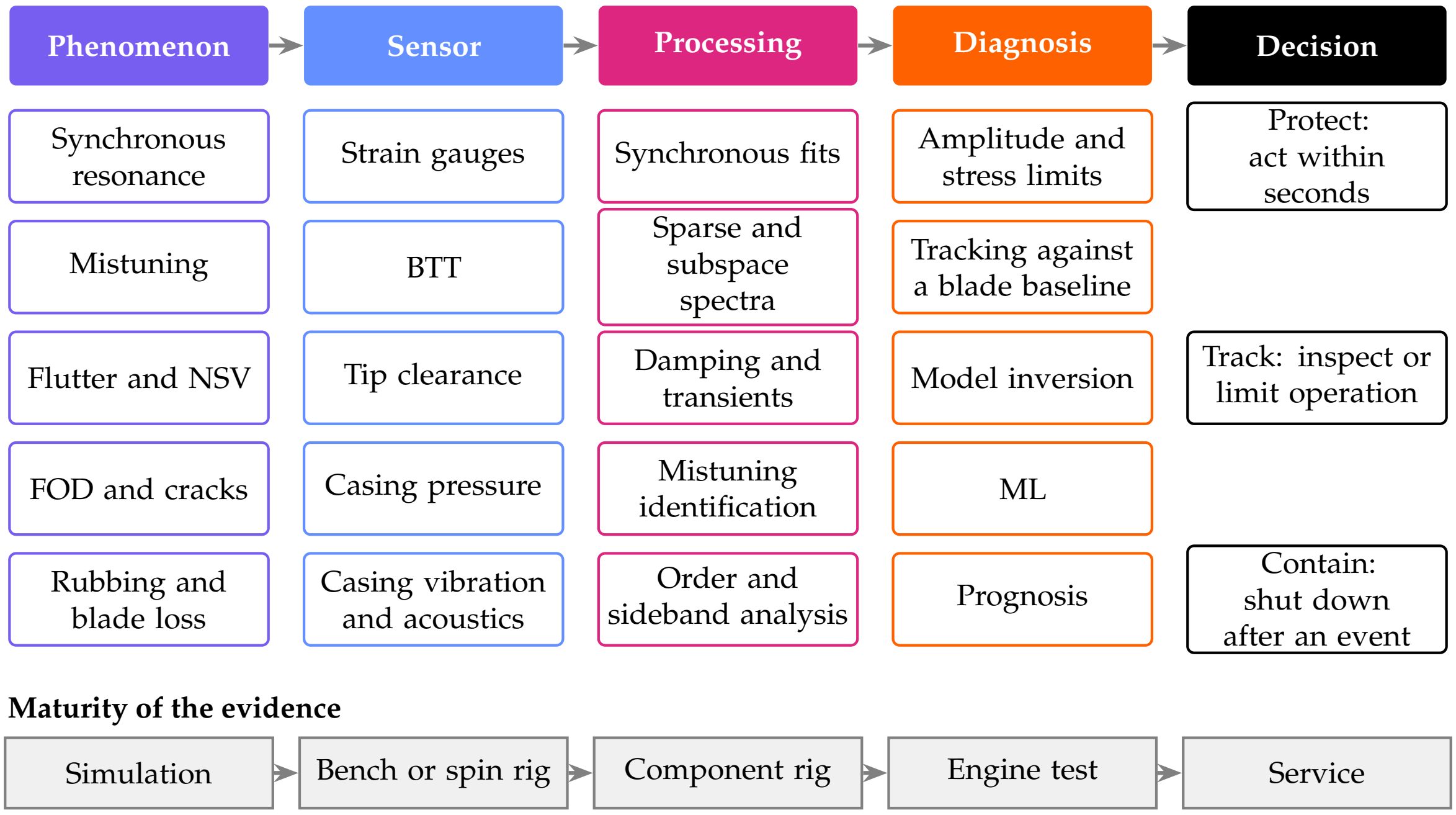
\begin{figure}[!htp]
\centering
\begin{tikzpicture}[every node/.append style={font=\small},h/.style={rounded corners=2pt,align=center,text width=2.62cm,minimum height=0.85cm,text=white,font=\small\bfseries,inner sep=2pt},c/.style={draw,thick,rounded corners=2pt,align=center,text width=2.62cm,minimum height=0.98cm,inner sep=2pt},a/.style={-{Stealth[length=2.6mm]},very thick,gray}]
\def\dx{3.14}
\foreach \k/\col/\t in {0/cB/Phenomenon,1/cA/Sensor,2/cC/Processing,3/cD/Diagnosis,4/black/Decision}\node[h,fill=\col](h\k) at (\k*\dx,0){\t};
\foreach \k/\col/\j/\t in {
0/cB/1/{Synchronous\\resonance},0/cB/2/{Mistuning},0/cB/3/{Flutter and NSV},0/cB/4/{FOD and cracks},0/cB/5/{Rubbing and\\blade loss},
1/cA/1/{Strain gauges},1/cA/2/{BTT},1/cA/3/{Tip clearance},1/cA/4/{Casing pressure},1/cA/5/{Casing vibration\\and acoustics},
2/cC/1/{Synchronous fits},2/cC/2/{Sparse and subspace\\spectra},2/cC/3/{Damping and\\transients},2/cC/4/{Mistuning\\identification},2/cC/5/{Order and\\sideband analysis},
3/cD/1/{Amplitude and\\stress limits},3/cD/2/{Tracking against\\a blade baseline},3/cD/3/{Model inversion},3/cD/4/{ML},3/cD/5/{Prognosis},
4/black/1/{Protect: act within\\seconds},4/black/3/{Track: inspect or\\limit operation},4/black/5/{Contain: shut down\\after an event}}
\node[c,draw=\col](n\k\j) at (\k*\dx,-1.18*\j){\t};
\foreach \k/\l in {0/1,1/2,2/3,3/4}\draw[a](h\k.east)--(h\l.west);
\foreach \t/\x in {Simulation/0,Bench or spin rig/1,Component rig/2,Engine test/3,Service/4}{\node[draw=gray,thick,fill=gray!12,align=center,text width=2.62cm,minimum height=0.75cm](m\x) at (\x*\dx,-7.75){\t};}
\foreach \k/\l in {0/1,1/2,2/3,3/4}\draw[a](m\k.east)--(m\l.west);
\node[anchor=south west,font=\small\bfseries,inner sep=1pt] at ($(m0.north west)+(0,0.08)$){Maturity of the evidence};
\end{tikzpicture}
\caption{Monitoring sequence used to organise this review, from the vibration phenomenon to the decision. Flight tests form a separate class and are not shown. NSV: non-synchronous vibration, defined in \cref{sec:flutter}.\label{fig:taxonomy}}
\end{figure}

The phenomena differ in the frequency they produce relative to rotation, in the time they need to grow, and in the pattern they form around the rotor. These three properties determine which sensor can observe them, and \cref{fig:taxonomy} places them at the start of the monitoring sequence.

\subsection{Synchronous Vibration}

A stationary pressure pattern with $n$ lobes around the annulus excites a rotating blade at $n$ times the rotation frequency, which defines the engine order (EO) $n$ \cite{ewins2010control}. Resonance requires that an EO line crosses a natural frequency in the Campbell diagram, which plots both against rotation speed, and that the pattern matches the shape of the mode around the disc \cite{ewins2010control}. In a tuned disc with $N$ blades, EO $n$ excites only the nodal diameter $d$ for which $n = kN \pm d$, where $k$ is an integer. On a turbocharger impeller with 12 blades, for instance, EO 24 excited mainly zero nodal diameters and EO 20 mainly four \cite{sasakaros2026determination}. Mistuning relaxes this condition. The number of modes in a bladed disc makes some crossings within the running range unavoidable, so designers judge them by mode shape and damping \cite{srinivasan1997flutter,ewins2010control}. The excitation does not come from upstream vanes alone. In a 2.5-stage compressor, the first rotor was excited by the downstream stator through its potential field and through acoustic modes, and the content of the excitation changed with the operating point \cite{terstegen2019rotorstator}. In a 3.5-stage compressor, the computed tuned amplitude approximately doubled when the downstream stator was included in the model \cite{besem2016mistuned}.

The response also depends on how the crossing is traversed. Tests on an embedded blisk, a disc and its blades made in one piece, at sweep rates of 3.125 to 25 rpm/s showed that the peak frequency differed between acceleration and deceleration. At the fastest rate, the difference was about 0.15\% on average and 0.25\% at most, excluding three blades with a sudden jump \cite{leng2026transient}. The highest blade lost about 11\% of its peak during faster acceleration, and the identity of the highest blade changed. A comparison of amplitudes between runs is hence only meaningful at equal sweep rates. Uneven vane spacing further complicates the picture, since it splits one resonance into several weaker, overlapping ones \cite{leng2025experimental}. In that study, the highest gauge peak fell by 52\% at high loading, but the orders overlapped, and the probe layout optimised for two single orders no longer resolved the response.

Component failures show the cost of small margins. Two impeller failures in an auxiliary power unit were associated with a splitter blade mode lying 1.80 to 9.36\% from the fourth EO, against a design criterion of 10\% \cite{chen2025analysis}. The measured stress remained within the design limits, so thin sections and rough machining were also named as contributors.

Blades mounted in slots add friction, which is the main source of mechanical damping in use \cite{ewins2010control}. Published quality factors range from 50 to 140 for root damping and from 15 to 250 for platform damping, against 3000 to 10,000 for the material alone \cite{srinivasan1997flutter}. Friction also makes the response depend on amplitude. In a turbine rig, the flutter amplitude rose with speed and then fell, which was attributed to microslip in the fir-tree root \cite{corral2019flutter}. Damping and amplitude measured on a blisk therefore do not transfer to inserted blades, and a change in either may come from the joint and not from the blade.

\subsection{Mistuning}

Small differences between blades split and localise the modes of a bladed disc. The degree of localisation is governed by the ratio of the coupling between blades to the spread of their frequencies \cite{pierre1987localization}. Whitehead derived an upper limit of $(1+\sqrt{N})/2$ for the amplification of the response of $N$ blades and considered an increase above 20\% to be abnormal \cite{whitehead1966effect}. Ewins likewise expected increases of up to 20\% for ordinary blade scatter \cite{ewins1969effects}. Measurements on modern blisks have shown larger values. In a blisk with 33 blades, the frequency standard deviation was only 0.32\%. At the resonance of its highest blade, the measured maximum was 5.77 times the average amplitude and 3.64 times the computed tuned amplitude, against a Whitehead limit of 3.37 \cite{besem2016mistuned}. As the tuned value was computed, this does not demonstrate a violation of the limit. On a low-speed compressor with 46 blades, the measured maximum was 1.56 and 1.71 times the average of the blade peaks at two resonances \cite{fan2025experimental}, a ratio that is defined differently.

Mistuning has three implications for monitoring. First, the blade with the highest stress is seldom known in advance, and a model that predicted the average amplitude to within 1\% still failed to identify it \cite{fan2025experimental}. Monitoring a few blades can therefore miss the critical one, as was also observed on a composite fan with blade-to-blade amplitude variations of about 50\% \cite{brandstetter2025ecl}. Second, the mistuning pattern is a baseline against which damage must be detected. Sector frequencies are not always random, since two nominally identical rotors shared nearly the same pattern, possibly due to tool wear \cite{feiner2003mistuningb}. Third, rotation modifies the baseline, because centrifugal stiffening reduces the mistuning ratios as speed rises \cite{feiner2003mistuning}, and Coriolis forces split the travelling wave modes by an amount comparable with typical mistuning \cite{nikolic2007coriolis}.

Intentional mistuning is used against flutter, with side effects that must be measured. Paint applied to a fan blisk removed part-speed flutter and lowered the highest amplitude of one resonance by 8.5\%, while another rose by 1.5\% \cite{figaschewsky2017design}. Alternate mistuning suppressed flutter of a low-pressure turbine rotor at every density tested \cite{corral2019flutter}. On a composite fan, however, mistuned builds vibrated more than the tuned build in non-synchronous vibration, contrary to the prediction \cite{brandstetter2024experiments}.

\subsection{Flutter and Non-Synchronous Vibration}\label{sec:flutter}

Flutter is self-excited and usually occurs away from integer orders, so departure from the EO lines is its classical signature in tests \cite{srinivasan1997flutter}. In fans at part speed, it involves the first flap mode in forward travelling waves with few nodal diameters and does not require a stalled blade \cite{vahdati2016aeroelastic,vahdati2020review}. The mechanism combines flow separation that starts near 65\% of the span and spreads towards the tip with acoustic waves that propagate upstream but not downstream \cite{vahdati2016aeroelastic}. Computations on a scaled fan found the separated region to be stabilising and the shock to be destabilising \cite{huang2022uncovering}, which contradicts this explanation and suggests that the mechanism depends on the blade. Computations on another fan indicated that closing the inner part of the blade, or bleeding about 0.2\% of the inlet flow over the tip, delays the instability \cite{stapelfeldt2019improving}. Neither remedy was tested.

The time to reach a dangerous amplitude can be short. Flutter of a transonic compressor blisk exceeded the fatigue limit in less than 1 s \cite{holzinger2016self}. In a scaled fan, the tip amplitude remained nearly constant until 32.2 s into the test and then grew to 13.61 mm, about 8.5\% of the chord, within 3.5 s \cite{huang2022uncovering}. The mean flow gave no warning in the compressor tests, as the pressure rise continued to increase during flutter \cite{holzinger2016self}.

Non-synchronous vibration (NSV) has been attributed to aerodynamic instabilities near the tip whose frequency approaches that of a blade mode, either through resonance of the tip clearance flow \cite{thomassin2011tip} or through vortex shedding coupled with the tip flow \cite{kielb2003blade}. It usually occurs at part speed, under conditions in which the classical flutter parameters indicate stability \cite{kielb2003blade}. A larger tip clearance increased the vibration in one compressor \cite{thomassin2011tip}. In a 47-blade transonic rotor, the stress after lock-in was about 19 times that before it and passed the warning value within 8 s \cite{wang2024experimental}. In a six-stage compressor, a pressure disturbance was present on the casing for more than 100 s before the blades responded \cite{cheng2024non}. The latter value came from one slow throttling manoeuvre and is not a general warning time. The authors proposed that non-integer casing components precede the vibration in NSV and accompany it in flutter \cite{cheng2024non}, which would make casing pressure a means of separating the two.

Simulations clarify the lock-in but do not yet predict amplitudes. Vibration imposed at 0.1\% of the chord did not lock the disturbances in two studies, whereas values of 1 to 3\% reorganised them \cite{wang2024experimental,tharreau2026non}. For an ultra-high bypass ratio fan, the computed damping was intermittently negative at one amplitude and positive at twice that amplitude, which points to a limit cycle \cite{fiquet2024uhbr}. On a power generation compressor, high vibration occurred when a disturbance matched a blade mode in both frequency and wavenumber \cite{hernley2024relationship}. Rotating stall excites several modes at once \cite{kharyton2014using}, and its reported precursors appear from a few to thousands of revolutions before onset \cite{liu2025advances}.

\subsection{Foreign Object Damage, Cracks, and Rubbing}\label{sec:damage}

Impact damage reduces fatigue strength without leaving a clear dynamic signature. Impacts of 1 mm glass spheres lowered the fatigue limit of titanium specimens to slightly over half of the undamaged value in the worst case \cite{nicholas1999critical}. For sub-millimetre notches on a compressor blisk blade, computations gave frequency changes mostly within $\pm$0.05\%, about one order of magnitude below the usual scatter between blades, while the fatigue strength fell by up to 37.6\% \cite{hanschke2017effect}. Impact events themselves are easier to observe. An ice drop in a seeded engine test displaced neighbouring fan blades permanently by about 0.25 mm at the tip \cite{tappert2001autonomous}. Simulations of bird strike add a warning, since the undamaged blade that trails the damaged one may be the one that fails \cite{vahdati2020review}.

A crack lowers the stiffness locally and may open and close during vibration. Frequencies fall slowly at first and fast only in the severe stage \cite{ma2023review}. The contact between crack faces produces superharmonic and subharmonic components, a constant offset, and an increase in damping \cite{ma2023review}. The offset and the harmonics also appear in a coupled model of shaft, disc, and blades \cite{wu2025vibration}. In computations on one blade, contact reduced the frequency shift of one mode compared with an always open crack but hardly changed that of another \cite{saito2009efficient}. Tests on steel compressor blades showed that a crack makes the resonance curve lean and creates two stable branches, whereas a machined notch of the same size does not \cite{witos2008modal}. In that study, the notched blade lost 80 Hz in the torsion mode against 27 Hz for the cracked one. Notches are thus a poor substitute for cracks, although most laboratory studies cited below rely on them.

Rubbing between blade and casing is driven by the loss of clearance and by the coincidence of travelling waves in both parts \cite{jacquetrichardet2013rotor}. Many rubbing experiments use simplified blades at low speed, although some rigs have run real blades at 20,000 rpm and above \cite{ma2016review}, and tests with practical blades are still requested \cite{prabith2020numerical}. A signature reported on the casing is the blade passing frequency (BPF) with sidebands spaced at the rotation frequency \cite{guo2015study,prabith2020numerical}. Light rubs left no important trace on the shaft in a simulated dual-spool engine, although they were visible in the blade response \cite{remoundos2026integrating}. A rig study showed that the amplitude at the rotation frequency (1X) can fall as well as rise during rubbing, depending on the stage, so an alarm based only on a rising 1X level would miss some cases \cite{zhou2026vibration}.

\subsection{Implications}

The phenomena divide into two monitoring problems. Flutter, NSV, surge, and rubbing develop within seconds and call for protection, with an alarm derived from amplitude and frequency content in real time. Mistuning, FOD, and cracks change the dynamics by small amounts, without the immediate growth of amplitude seen in flutter, and call for tracking against a baseline of each blade. A single system is rarely designed for both, and the published accuracy figures must be read with the problem in mind.

\section{Sensing}\label{sec:sensing}

\cref{tab:sensors} compares the sensors by what they observe, the accuracy demonstrated, the main limit, and the highest level of evidence found. The accuracy figures come from different tests and are not directly comparable.

\begin{table}[!htp]
\caption{Sensors for blade vibration and tip clearance. The accuracy or resolution is that reported in the cited work, under its own conditions.\label{tab:sensors}}
\footnotesize
\setlength{\tabcolsep}{4pt}
\renewcommand{\arraystretch}{1.25}
\begin{tabularx}{\textwidth}{@{}>{\raggedright\arraybackslash}m{2.2cm}>{\raggedright\arraybackslash}m{2.5cm}>{\raggedright\arraybackslash}X>{\raggedright\arraybackslash}X>{\raggedright\arraybackslash}m{2.7cm}@{}}
\toprule
\textbf{Sensor} & \textbf{Observable} & \textbf{Reported accuracy or resolution} & \textbf{Main limits} & \textbf{Highest level found}\\
\midrule
Strain gauge & Local strain, few blades & Sensitivity spread of $\pm$15\% between gauges, one blade at 65\% of nominal \cite{brandstetter2025ecl} & Short life, few blades, alters blade and flow \cite{russhard2015rise} & Engine ground test \cite{viswanatharao2021gas}\\
Optical BTT & Arrival time, all blades & Noise of 5 $\mu$m \cite{zielinski2000noncontact}; 1.0 to 4.5\% in amplitude against gauges in a spin rig \cite{battiato2017forced} & Contamination, window purge, one sample per pass \cite{chen2021comprehensive,cardwell2008use} & Engine ground test \cite{cardwell2008use,aldabaldetreku2025real}\\
Capacitive & Clearance, arrival time & Noise of 15 $\mu$m \cite{zielinski2000noncontact}; $\pm$0.06 mm predicted for clearance at 1 mm \cite{muller1997capacitive} & Cable faults, sensitivity changes with heat \cite{muller1997capacitive} & Engine ground test \cite{muller1997capacitive}\\
Eddy current & Clearance, arrival time & Scatter of 0.026 mm at 800 \textdegree C on a small rotor \cite{sridhar2017high} & Trigger shift with speed and gap \cite{jamia2018simulating,cardwell2008use} & Engine ground test \cite{chana2011disk,cardwell2008use}\\
Inductive, magnetoresistive & Arrival time & 0.65 to 0.75\% in frequency for a low-cost inductive probe with one algorithm, up to about 2.2\% with another, after filtering \cite{smith2026low} & Temperature, bandwidth \cite{smith2026low}; ferromagnetic blades only for magnetoresistive sensors \cite{prochazka2014new} & In service, steam turbines \cite{kumar2023detection} and gas turbines \cite{yu2016distributed}\\
Microwave, radar & Clearance, arrival time, surface velocity & 0.021 mm on a compressor disc \cite{woike2010microwave}; under 5 and 6\% of the peak against light probes in two events \cite{inoue2026compressor} & Installation offset \cite{woike2014structural}, low update rate \cite{violetti2012new}, calibration for each machine \cite{inoue2026compressor} & Engine ground test, clearance only \cite{violetti2012new}\\
Laser vibrometry, imaging & Surface velocity, shape & Within 4\% of the scope limit, the allowable HCF amplitude, against gauges \cite{brandstetter2025ecl} & Optical access, data volume, no real-time result \cite{brandstetter2025ecl,rothberg2017international} & Compressor and fan rigs \cite{neumann2015laser,brandstetter2025ecl}; flight for static propeller deflection \cite{boden2016flight}\\
Casing pressure & Pressure waves of blade modes & 3.6\% mean difference to BTT at one resonance \cite{zheng2026development} & Mistuning must be known, sensor scatter \cite{zheng2026development} & Compressor and turbine rigs \cite{corral2019flutter,zheng2026development,hernley2024relationship}\\
Casing vibration & Structural response of the casing & No calibration to blade amplitude found & Weak excitation by minor faults, masking by other sources \cite{mevissen2019review,almomani2026comprehensive} & In service, industrial gas turbines \cite{feng2023gas,hu2025fault}\\
\bottomrule
\end{tabularx}
\end{table}

\subsection{Blade Tip Timing}\label{sec:btt}

\begin{figure}[!htp]
\centering
\begin{tikzpicture}[every node/.append style={font=\small},a/.style={-{Stealth},thick}]
\draw[gray,line width=2.4pt](0,0) circle (2.5);
\foreach \i in {1,...,7}\draw[cB,line width=3pt]({45*\i}:0.9)--({45*\i}:2.2);
\draw[cB!45,dashed,line width=2pt](0:0.9)--(0:2.2);
\draw[cD,line width=3pt](0:0.9) .. controls (1.5,0.02) .. (9:2.2);
\draw[thick,fill=gray!15](0,0) circle (0.9);
\draw[thick,fill=white](0,0) circle (0.25);
\foreach \g/\n in {32/1,72/2,112/3}{\draw[line width=5pt,cA](\g:2.42)--(\g:2.95);\node[cA] at (\g:3.45){Probe \n};}
\draw[line width=4pt,cC](-90:0.27)--(-90:0.62);
\draw[cC,thick](-80:0.62)--(-62:3.05);\node[cC,anchor=west] at (-62:3.2){OPR sensor};
\draw[a](200:1.45) arc[start angle=200,end angle=247,radius=1.45];
\node[cD,anchor=west] at (2.75,-0.05){Deflected blade};\draw[cD](2.75,-0.02)--(2.12,0.22);
\node at (0,-3.05){(a)};
\begin{scope}[shift={(6.75,-1.6)}]
\draw[a](0,0)--(6.2,0) node[anchor=north east,yshift=-2pt]{Time};
\draw[cC,very thick](0.3,0)--(0.45,0)--(0.45,1.5)--(0.65,1.5)--(0.65,0)--(0.8,0);\node[cC] at (0.55,1.8){OPR};
\draw[cD,very thick](2.5,0) .. controls (2.8,0) and (2.8,2.0) .. (3.05,2.0) .. controls (3.3,2.0) and (3.3,0) .. (3.6,0);
\draw[gray,dashed,very thick](3.7,0) .. controls (4.0,0) and (4.0,2.0) .. (4.25,2.0) .. controls (4.5,2.0) and (4.5,0) .. (4.8,0);
\draw[gray](3.05,2.0)--(3.05,2.75);\draw[gray](4.25,2.0)--(4.25,2.75);
\draw[{Stealth}-{Stealth},thick](3.05,2.6)--(4.25,2.6);\node[anchor=south] at (3.65,2.65){$t_{\mathrm{e}}-t_{\mathrm{a}}$};
\node[cD,anchor=north] at (3.05,-0.05){$t_{\mathrm{a}}$};\node[gray!70!black,anchor=north] at (4.25,-0.05){$t_{\mathrm{e}}$};
\node[cD,anchor=east] at (2.6,1.45){Measured};\node[gray!70!black,anchor=west] at (4.65,1.45){Expected};
\node at (3.1,-1.45){(b)};
\end{scope}
\end{tikzpicture}
\caption{Principle of BTT: (a) bladed disc with casing probes and an OPR sensor on the shaft, and (b) pulses at one probe. A blade deflected in the direction of rotation arrives early, so its displacement is positive. The deflection is exaggerated.\label{fig:btt}}
\end{figure}
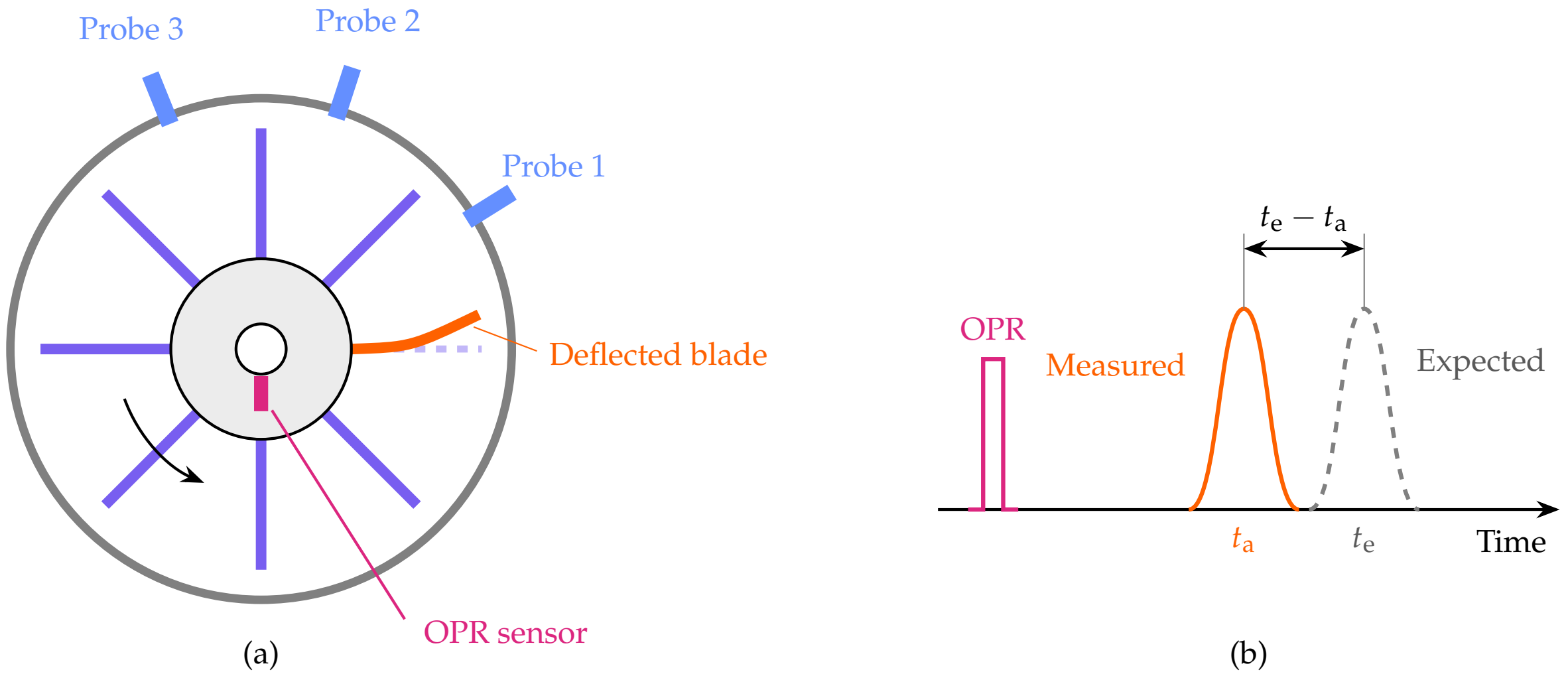

In BTT, a blade that vibrates arrives at a probe earlier or later than a rigid one. The principle is shown in \cref{fig:btt}. The tip displacement $\delta$ follows from
\begin{equation}
\delta = 2\pi R f_r \left( t_{\mathrm{e}} - t_{\mathrm{a}} \right),
\label{eq:btt}
\end{equation}
where $R$ is the tip radius, $f_r$ is the rotation frequency, $t_{\mathrm{e}}$ is the expected arrival time without vibration, and $t_{\mathrm{a}}$ is the measured arrival time. With this convention, $\delta$ is positive in the direction of rotation. The value contains the static deflection of the blade as well as its vibration. The expected time normally requires a once-per-revolution (OPR) signal. Each probe samples each blade once per revolution. A tone at the blade frequency $f_b$ therefore appears at
\begin{equation}
f_{\mathrm{app}} = \left| f_b - m f_r \right|,
\label{eq:alias}
\end{equation}
where $m$ is the integer that places $f_{\mathrm{app}}$ between zero and $f_r/2$. The rotation frequency has been quoted as 200 to 500 Hz \cite{li2023measurement}, but it is lower in large machines, such as 50 or 60 Hz in the steam turbines monitored in service \cite{kumar2023detection}. Only three to five probes can usually be fitted \cite{li2023measurement}. Synchronous vibration is harder to identify than asynchronous vibration, because a probe records the same displacement at every pass \cite{chen2021comprehensive,li2023measurement}.

The demands on timing are high. At a diameter of 1 m and 3000 rpm, a timing error of 1 $\mu$s corresponds to 157 $\mu$m \cite{diamond2021constant}. Vibration below 10 $\mu$m at a tip speed above 500 m/s requires a resolution of 20 ns or better \cite{li2023measurement}. The displacement error due to the clock equals the tip speed divided by the clock frequency \cite{chen2025development}. An analytical uncertainty model nevertheless attributed most of the uncertainty to the tip radius and the shaft reference angle rather than to timing, with 44.5 $\mu$m at 95\% confidence for a deflection of 300 $\mu$m \cite{capponi2024design}. That design case assumed electronics with a bandwidth of 1 GHz. A calibration device with traceable time intervals reached errors below 0.8\% after linear correction, although no blade vibrated in that test \cite{zhou2025accuracy}. Speed variation within a revolution is a further source of error. On an industrial compressor, the assumption of constant speed produced maximum mean tip errors of 748.2 and 3838.0 $\mu$m during run-down, which a state space model of the shaft speed reduced to 49.0 and 76.67 $\mu$m \cite{diamond2019improved}.

The blade tip introduces errors of its own. The probe observes the point of the tip that passes beneath it, which changes with untwist, axial shift, and mode shape. For compressor blades in vacuum, the difference between BTT and a laser vibrometer reached 10 to 12\%. Conversion for the direction of vibration, taken from finite element (FE) mode shapes, reduced it to 2 to 3\%, although 7 of 29 blades retained a high uncertainty because of tip defects \cite{mekhalfia2025aero}. On a turbocharger rotor, the probe plane was about 350 $\mu$m off target, and the FE factors between tip displacement and strain differed from experiment by up to 37\% before correction for this offset \cite{schafferus2026unified}. Tip geometry is not constant in service either, given that erosion and rubbing alter the edges that define the arrival time. Shrouded blades add a further restriction, since a turbine rig required fences made for the purpose on the shroud \cite{corral2019flutter}.

Early compressor tests established the capabilities that are still quoted. BTT agreed with strain gauges on three blades to within 15\% in amplitude during surge, and to within 1\% only on simple plate blades \cite{zielinski2000noncontact}. A demonstration on an engine in 2002 put the agreement at $\pm$25\%, which was judged insufficient to replace strain gauges at that time \cite{russhard2015rise}. The capability of detection was later quoted as typically 20 $\mu$m, without stated conditions \cite{russhard2015rise}. More recent spin rig studies report smaller differences, which are examined in \cref{sec:valid}.

\subsection{Probe Technologies and Tip Clearance}

Optical probes have the finest time resolution and are the most used in development tests, but contamination restricts permanent installation \cite{chen2021comprehensive,li2023measurement}. During outdoor tests of a Spey engine, rain contaminated the optical probes, and usable data were obtained on dry days only \cite{cardwell2008use}. Fibre bundles have measured clearance in a turbine rig with mean differences of 0.38 to 2.22\% against a discharge probe \cite{garcia2013optical}, and on a jet engine with a highest standard deviation of 34 $\mu$m \cite{garcia2016tip}. Neither value includes hot-section operation. A turbine test rig built for such sensors reached an inlet temperature of 427 \textdegree C, while the probe itself remained at 227 \textdegree C \cite{laing2013design}, so the temperature of the facility was not that of the sensor.

Capacitive probes combine clearance and timing in one sensor. On the BR710 engine, the predicted clearance uncertainty was $\pm$0.06 mm at 1 mm. However, cable faults disabled two of twelve compressor probes within about 100 h, and heat changed the sensitivity in the turbine \cite{muller1997capacitive}. In the laboratory, the extraction of arrival time was improved by fitting the pulse instead of triggering on an edge \cite{li2026capacitive,cao2025high}. Another study estimated the blade frequency from two capacitive probes to within 0.17\% of a strain gauge \cite{cao2023simultaneous}. A combined probe with an optical bundle inside an eddy current coil held the clearance error below 10 $\mu$m at a tip speed of 340 m/s on a toothed disc \cite{li2026eddy}. None of these laboratory studies demonstrated the measurement of blade vibration under engine conditions.

Eddy current sensors tolerate contamination and can operate in heat. A prototype detected blades up to 800 \textdegree C, at a tip speed that was low compared with engines \cite{sridhar2017high}. In early engine trials of an active sensor, the amplitude of the pulse grew as the clearance closed, which a fixed trigger registers as a false change of arrival time. After correction in the electronics, the sensor revealed the same resonances as optical probes on a Spey fan \cite{cardwell2008use}. Models of active and passive sensors reproduce this dependence on gap and speed, which is stronger with speed for passive sensors \cite{jamia2018simulating}. Single-coil sensors have monitored clearance on an engine bench and on a ducted propfan with specified error limits between 2 and 10\%, depending on stage and range \cite{borovik2020single}. Low-cost inductive switches identified frequencies to within 0.75\% of a strain gauge after low-pass filtering, and to about 2.2\% in the worst case, on a slow laboratory blisk. Their bandwidth excludes most engine stages \cite{smith2026low}. Magnetoresistive sensors offer a wide band and a static calibration, but they require ferromagnetic blades, which excludes titanium, and are rated up to 200 \textdegree C \cite{prochazka2014new}.

Microwave sensors have the strongest evidence of endurance in heat. A system at 24 GHz tracked clearance in the turbine of a 25 MW engine, and the probes had withstood more than 4500 h of laboratory ageing at 900 \textdegree C \cite{violetti2012new}. Its update rate of one value per second excludes blade vibration. Earlier microwave probes met a target of 0.025 mm on a real compressor disc \cite{woike2010microwave} but could not conclusively detect a notch in a simulated turbine disc \cite{woike2014structural}. Recent work moves from clearance to vibration. A radar at 77 GHz identified a blade frequency of 474.4 Hz against 473.56 Hz from an impact test, at rotor speeds of about 1000 rpm or less \cite{wu2025blade}. In a high-speed compressor, an array at 18 GHz combined with a neural network reproduced the deflection measured by light probes, with root mean square errors below 5 and 6\% of the maximum in two events. The network cannot be moved between shaft speeds \cite{inoue2026compressor}.

A review of clearance sensing found no method without a compromise among temperature, range, and calibration \cite{yu2020review}. Clearance carries diagnostic information of its own, since rubbing, creep, and blade loss change it directly, while BTT resolves the tangential motion. The combination is natural because several probe types deliver both quantities. A recent review lists their fusion as future work \cite{wang2026review}, and one engine test used both to diagnose a rub \cite{wang2025novel}. Where speed changes quickly, clearance estimates need the same care as BTT. An OPR-based method erred by 1.305 mm during rapid speed change at low speed, against 0.294 mm for a method that estimates the speed from the blades \cite{guo2025improving}.

\subsection{Strain Gauges and Optical Reference Methods}

Strain gauges remain the reference for stress, and their own errors deserve attention. On the ECL5 fan, one gauge delivered only 65\% of the nominal sensitivity, which was attributed to improper bonding, and a spread of $\pm$15\% was not uncommon in other campaigns \cite{brandstetter2025ecl}. In a hot vacuum rig, two of thirteen gauges failed at the start of the campaign \cite{maywald2015vacuum}. Gauge placement errors of $\pm$2\textdegree{} and $\pm$0.3 mm changed the measured strain by up to 12\% on a turbocharger rotor \cite{schafferus2026unified}. Part of the disagreement attributed to BTT may therefore belong to the reference.

Laser Doppler vibrometry was first applied to turbine blades in 1969. Its use on rotors is limited by line of sight and by speckle noise at multiples of the rotation frequency \cite{rothberg2017international}, and tracking versions are still largely confined to laboratories \cite{gwashavanhu2016rotating}. Tracking a blade with moving mirrors gave a magnitude within 2.5\% of high-speed photogrammetry at about 992 rpm \cite{gwashavanhu2016rotating}. A laser distance sensor on a transonic compressor measured clearance with an uncertainty below 5 $\mu$m and found the same non-synchronous frequencies as capacitive BTT, yet its amplitudes were about three times larger \cite{neumann2015laser}. The difference was attributed mainly to the different measurement positions on the blade, which shows that agreement in frequency does not imply agreement in amplitude. High-speed imaging of the ECL5 fan agreed with strain gauges and BTT, but produced about 3 GB/s and could not resolve the third mode \cite{brandstetter2025ecl}. Digital image correlation has been prepared for fans of similar type and has so far been demonstrated on a blower at a tip speed of 50 m/s \cite{goessling2023high}.

\subsection{Casing Pressure, Casing Vibration, and Acoustics}\label{sec:casing}

A vibrating blade modulates the pressure field that rotates with it. For a mode with frequency $f_b$ in the rotating frame and $d$ nodal diameters, a fixed sensor observes $f_b + d f_r$ for a wave travelling forward and $\left| f_b - d f_r \right|$ for one travelling backward. The blade row also scatters the wave into patterns that differ by multiples of the blade count. In a rotor with 47 blades during NSV, the disturbance and the blade response, both near 4.3 EO in the rotating frame, appeared on the casing at 33.7 and 13.3 EO \cite{cheng2024non}. The shift was used on a turbofan, where fan flutter near 290 Hz appeared in the casing vibration at about 588 Hz, the blade frequency plus twice the spool speed \cite{viswanatharao2021gas}. In a turbine rig, casing pressure separated at least ten unstable nodal diameters that BTT could not distinguish, since the modes shared nearly the same frequency \cite{corral2019flutter}. The pressures amounted to a few tens of pascals and decayed with distance.

Quantitative use is at an early stage. Pressure sensors on a stator vane detected a torsional resonance, but the drop in covariance at resonance was small compared with the scatter between revolutions \cite{murray2015detection}. A reconstruction from casing pressure on a high-speed blisk gave a mean amplitude of 0.200 mm against 0.193 mm from BTT \cite{zheng2026development}. The mean combined four estimates between 0.177 and 0.247 mm, so the agreement of 3.6\% overstates the certainty of a single one. Casing pressure weighted by the blade response was nearly linear with vibration amplitude over eleven operating points on a power generation compressor, with a slightly different slope for two nodal diameters \cite{hernley2024relationship}.

Casing vibration reveals the consequences of blade faults more reliably than their onset. It showed blade loss in an industrial gas turbine \cite{feng2023gas} and a cut blade on aero-engine test rigs \cite{hu2025fault,hu2026noisevibration}. A rub changed the casing spectrum of a small turbojet \cite{guo2015study}, and thermal bending of the shaft with rubbing was recorded on a miniature engine \cite{cywka2024vibroacoustic}. In an engine test with a controlled rub, however, clearance and rotor vibration indicated the contact, whereas casing vibration showed no clear anomaly \cite{wang2025novel}. Earlier reviews reached the same judgement for minor faults \cite{mevissen2019review,abdelrhman2014condition,almomani2026comprehensive}, and the overall level is often dominated by imbalance and misalignment \cite{abdelrhman2012review}. Estimation of blade frequencies from casing pressure and vibration was shown on a rig with 19 flat blades. In the accompanying model, one thinned blade hid the other 18 in the averaged spectrum \cite{forbes2013estimation}.

Fusion of accelerometers and microphones classified sawn cracks of 10 and 20 mm in a small compressor with accuracies above 98\% at fixed speeds. Classifiers of single signals transferred to a new speed gave only 37.6 to 68.6\% \cite{song2022data}. Microphones and casing accelerometers are attractive since they need no opening above the blades. Their limitation is the transfer path between blade and sensor, for which, to the best of the author's knowledge, no calibration to blade amplitude has been reported.

\subsection{Assessment}

BTT is the only method shown on engines that observes the motion of all blades of a row without instrumenting them. It is also the only non-contact method with a described route into engine certification, as discussed in \cref{sec:cert}. The obstacles to permanent use are contamination, casing openings, and the need for a stable reference. For hot stages, clearance has been measured on running engines, but the author is not aware of any vibration measurement in a hot engine stage with an independent reference. The closest cases are a turbocharger turbine with inlet air at 500 \textdegree C \cite{schafferus2026unified} and a heated impeller in a spin rig \cite{maywald2015vacuum}. Casing pressure deserves more attention for flutter and NSV, because an array of sensors can identify the nodal diameter and, in NSV, the disturbance may precede the blade response \cite{cheng2024non}. Casing vibration is suited to protection after an event, and, in the author's view, the available evidence does not support its use as an indicator of small blade cracks.

\section{Signal Processing}\label{sec:proc}

Processing is, after diagnosis, the most studied stage among the works read. In total, 43 original works address it primarily, and 23 of these use a bench or spin rig as the highest test level. \cref{tab:methods} summarises the families together with the diagnostic methods of \cref{sec:diag}.

\begin{table}[!htp]
\caption{Processing and diagnostic method families: data needed, performance reported, and highest level of evidence. The performance figures refer to the conditions of each study. ROM: reduced-order model.\label{tab:methods}}
\footnotesize
\setlength{\tabcolsep}{4pt}
\renewcommand{\arraystretch}{1.25}
\begin{tabularx}{\textwidth}{@{}>{\raggedright\arraybackslash}m{2.7cm}>{\raggedright\arraybackslash}m{4.3cm}>{\raggedright\arraybackslash}X>{\raggedright\arraybackslash}X>{\raggedright\arraybackslash}m{2.5cm}@{}}
\toprule
\textbf{Family} & \textbf{Data needed} & \textbf{Reported performance} & \textbf{Main weakness} & \textbf{Highest level found}\\
\midrule
Synchronous fits & Two or more probes, speed sweep, often the EO & Amplitude within 9.6\% \cite{rigosi2017synchronous} and 4.54\% \cite{battiato2017forced} of gauges & Isolated resonance required & Turbocharger test bench \cite{sasakaros2025determination}; steam turbine at commissioning, without gauges \cite{heath2000new}\\
Sparse reconstruction & Three to eight probes, steady speed & Frequency within 0.0413\% of a gauge \cite{cao2024gridless} & Amplitude bias, user parameters & Compressor rig with a cracked blade \cite{bouchain2019blade}; engine test, without amplitude reference \cite{wu2020adaptive}\\
Subspace methods & Two to four probes, model order & Frequency within 1.14\% of gauges \cite{li2025esprit} & Ambiguity between related tones \cite{wang2026theoretical} & Spin rigs \cite{li2025esprit,wang2025subspace}\\
Mistuning identification & All blades, ROM, isolated mode family & Correlation of 0.76 to 0.86 with bench data \cite{gillaugh2019mistuning} & Good fit with wrong parameters \cite{hall2024identification} & In service, steam turbines \cite{kumar2023detection}; compressor rigs \cite{gillaugh2019mistuning,figaschewsky2019inverse,hall2024identification}\\
Frequency tracking & Baseline for each blade, repeated runs & More than 30 cracked blades confirmed \cite{kumar2023detection} & Thresholds not stated, small cracks missed & In service, steam turbines \cite{kumar2023detection,techy2022turbine}\\
Static tip position & Blade position with corrections & Disc crack size in agreement with inspection \cite{chana2011disk} & Blade reseating, starter flaws & Engine ground test \cite{chana2011disk}; in service, tip loss on a gas turbine \cite{yu2016distributed}\\
Supervised ML & Labelled faults & 88.2\% for crack depth \cite{zhu2023blade} and 74.99 to 98.53\% across speeds \cite{ding2024novel} on benches; 100\% on simulated images \cite{pan2025breathing} & Division of the data, few specimens & Compressor rig, for stall \cite{quan2024detection}; small UAV flights\\
Unsupervised or trend features & Healthy record & Flutter separated by eye \cite{viswanatharao2021gas}; fracture flagged at once \cite{hu2025fault} & No false alarm rate & In service, single events \cite{feng2023gas,hu2025fault}\\
Physics-informed surrogates & FE model & Amplification within 1.6\% in one example \cite{kelly2023physics} & Forward problem only & Simulation \cite{kelly2023physics,fan2025physics,zhang2026raphy}\\
\bottomrule
\end{tabularx}
\end{table}

\subsection{Reference Signal, Arrival Time, and Probe Layout}\label{sec:layout}

The OPR sensor is prone to failure and usually duplicated, and the loss of its signal usually stops the analysis \cite{russhard2014derived}. The reference can instead be derived from the arrivals of all blades. On engine data, this reduced the uncertainty at peak response from 6 to 2\% in the example shown \cite{russhard2014derived}. Other approaches use the time between probes or neighbouring blades. One identified resonance parameters without an OPR signal on an industrial compressor, with a difference of 4.55\% in amplitude for the reference blade, but of about 41 and 30\% for two others \cite{wang2020novel}. With a single probe, the frequency of eight blades was tracked in a speed sweep \cite{cao2023opr}, and the spacing between neighbours singled out two notched blades \cite{wang2025opr}. A velocity-based variant followed two cracks to fracture in a spin rig \cite{zhang2026velocity}. A reference taken from other blades is itself affected if those blades are damaged or strongly mistuned \cite{wang2026blade}, which weakens the approach in the very situation it must detect.

Arrival detection depends on the shape of the pulse. A phase-based method was more tolerant of electrical noise than threshold triggers \cite{diamond2021constant}. A fast algorithm for optical signals ran in 4.8 to 35.5\% of the recording time on two aero-engines and an axial fan \cite{aldabaldetreku2025real}. Methods that use both arrival and departure times double the information from each probe, and strain gauges confirmed the identified EO on a centrifugal compressor \cite{fan2024blade}.

Probe positions determine what can be resolved. A nearly equal spacing gave a condition number of about 1.98 $\times$ 10\textsuperscript{4} for one synchronous case, against 1.92 for a recommended layout \cite{tchuisseu2022optimizing}. Criteria from compressed sensing favour other layouts. In simulation, layouts close to an equiangular tight frame kept a higher reconstruction success than layouts of minimum coherence when probes were lost \cite{zhang2021optimization}. A criterion based on the estimation bound reduced the largest frequency error on a rig from 6.01 to 0.81\%, and the strain amplitude error remained between 9.53 and 11.66\% \cite{zhao2026crlb}. These optimisations need the expected orders, or at least their upper limit. When the response contains others, the layout may fail, as reported for unevenly spaced vanes \cite{leng2025experimental}. A simulator study also showed that the freedom to choose the probe spacing differs between methods. For two synchronous frequencies, the allowable range was 2\% of the maximum possible spacing for an autoregressive method and 62\% for a sine fit \cite{mohamed2020experimentally}.

\subsection{Synchronous Vibration}

Classical methods fit a sinusoid at a known EO to the displacements of several probes, or identify the resonance from the trajectory of two probes during a sweep \cite{heath2000new}. On a steam turbine at commissioning, the two-probe method gave the order of two close modes that the usual single-probe analysis could not separate, although mistuning and large amplitudes reduce its accuracy \cite{heath2000new}. Comparisons on simulated data defined their limits early. Autoregressive methods became biased for short records and for probes that cover a small part of the vibration cycle, and no method coped with every effect \cite{carrington2001comparison,dimitriadis2002blade}. Tests on a slow fan with nine probes gave mean engine orders of 2.14 and 1.99 in two cases for a true value of 2 with the best of four methods. In the first case, three of eight blades gave no answer because of missing pulses \cite{gallegogarrido2007class}.

Current methods achieve small errors when the resonance is isolated. A two-probe method identified the correct EO at three resonances and the amplitude to within 7.1 or 9.6\% of strain gauges, depending on the formula \cite{rigosi2017synchronous}. A blisk study reported amplitude differences of 1.02 to 4.54\%, including a shrouded disc whose amplitudes were an order of magnitude smaller \cite{battiato2017forced}. An improved circumferential fit reduced the mean amplitude error from 13.49 to 4.06\% in one simulated case, yet it identified at most 15\% of the orders when the probe spacing on the resonance was reduced to 55\% \cite{liu2020improved}. An iteratively reweighted periodogram, with a frequency grid refined around the expected natural frequency, lowered the scatter of the results of each blade between test conditions \cite{li2021adaptive}. Voting over the spectral peaks of all blades and crossings determined the engine orders of a turbocharger, with amplitudes about 5\% above those of a commercial system that shared the probes \cite{sasakaros2025determination}.

\subsection{Asynchronous Vibration and Spectral Reconstruction}

Reconstruction from undersampled data requires either a known band or sparsity. Interpolation within a known band recovers a component when its bandwidth is below the rotation frequency \cite{hu2015non}. Two probes, whose records were combined with several time delays, identified a blade frequency within 0.1\% in one record. The success rate over 100 segments varied from nearly 100 to about 25\%, depending on the layout and the delays \cite{cao2023active}. Sparse methods search for the few components that explain the data \cite{lin2016sparse,pan2017sparse}. With real compressor data, a block matching pursuit followed the onset of a blade crack and required 17 min for a spectrogram that took 27 h with a minimum variance method \cite{bouchain2019blade}. Gridless formulations remove the error of the frequency grid and agreed with a strain gauge to 0.0413\%, on one blade at two speeds \cite{cao2024gridless}.

Subspace methods are the main alternative. Applied with two probes, a formulation based on the estimation of signal parameters via rotational invariance techniques (ESPRIT) stayed within 1.14\% of strain gauges over five blades and processed 400 s of data in 56 s \cite{li2025esprit}. The choice of the signal subspace governs the result, and too small a dimension makes the method fail \cite{wang2025subspace}. Wang et al. \cite{wang2026theoretical} explained why real components may vanish: two tones that differ by a multiple of the rotation frequency are both suppressed. Varying the rotation speed can replace missing probes, with at least three sampling rates needed to identify one frequency without ambiguity \cite{wang2025flexible}.

Amplitude is the weak point of this family. On one rig, five methods agreed on frequencies, some of them searched around the result of another, while six amplitude estimates differed by a factor of about two \cite{wang2023amplitude}. A regression at a known range of orders recovered a simulated unit amplitude as 0.813 \cite{wu2020adaptive}. In tests on industrial machines, the best frequency estimators did not return true amplitudes, and a separate sine fit was needed \cite{kharyton2017discussion}. The authors concluded that BTT analysis had not matched strain gauge accuracy. Waveform-based approaches that exploit the shape of the capacitive pulse promise amplitudes from one sensor \cite{heller2020method}, but have been verified only against the model that generated the data. As a consequence, a stress limit applied to an amplitude from a sparse method carries an error that is rarely quantified.

\subsection{Damping, Transients, and Modal Parameters}

Damping determines the amplitude at resonance and is biased by the sweep. Steady-state fits overestimated a damping ratio of 0.001 by 50 to 134\% in simulated sweeps, whereas a transient fit remained within 1.21\% \cite{bornassi2021vibration}. Extension to two close modes reduced an error of 35.3\% to at most 1.20\% \cite{bornassi2022tip}. The same bias affects envelope methods for strain gauges, by up to about 100\% at realistic sweep rates \cite{carassale2018wavelet}. On a transonic compressor, damping of the first mode varied between about 0.3 and 0.9\% with throttle \cite{klausmann2024darmstadt}, hence a change of damping cannot be assigned to a crack unless the operating point is controlled.

Modal identification on a rotating blisk has reached all blades. Frequency response functions from BTT under rotation and from gauges at rest correlated at 0.88 to 0.97 for one excitation position and fell below 0.53 on three of five blades for another \cite{xiao2026modal}. Operational identification from BTT under broadband excitation recovered frequencies to within 0.08\% in simulation. The largest damping error among 22 modes was 116\% with one subspace method and 23\% with another \cite{salhi2008modal}. Time-frequency methods developed for general machinery \cite{feng2013recent} assume adequate sampling and cannot be transferred to BTT data without reconstruction.

\subsection{Nodal Diameters and Mistuning Identification}\label{sec:mistid}

The amplitudes of all blades allow a description of the disc rather than of isolated blades. The spectrum of nodal diameters measured on a turbocharger contained the expected component and several others at each resonance, due to mistuning \cite{sasakaros2026determination}. Reduced-order identification estimates the frequency deviation of each sector. The approach was formulated with system modes at rest \cite{feiner2003mistuning,feiner2003mistuningb} and later applied to rotating tests. For a compressor blisk, sector mistuning from BTT correlated with bench values at 0.76 to 0.86 \cite{gillaugh2019mistuning}. Treating each blade as an isolated oscillator gave a wrong pattern for weakly mistuned rotors \cite{figaschewsky2019inverse}. This is a caution for damage detection, which often relies on that assumption.

The identification has limits that a good fit can hide. On a research compressor, the mistuning was repeatable over four sweeps, but the aerodynamic coefficients were unrealistic, and a simulation showed that a fit error below 0.3\% can coexist with badly wrong parameters \cite{hall2024identification}. A recent method recovered the stiffness pattern of an industrial rotor in agreement with two older methods, yet in the plotted comparison all of them overpredicted the measured peaks, by a factor of about two or more \cite{krizak2024optimization}. With two probes and both edges of the blade, frequencies predicted from identified mistuning were within 2\% of a laboratory reference \cite{wang2026enhanced}. That error exceeds the shift expected from an early crack, as discussed in \cref{sec:disc}.

\subsection{Assessment}

Frequency identification is the mature part of BTT processing, with several methods within about 1\% of strain gauges on rigs, if the best method or layout of each study is taken. Amplitude, damping, and identified mistuning are less secure, because they depend on the sweep, the probe layout, and the assumed model, and a good fit does not reveal an error in them. Further gains in frequency accuracy at a steady speed are therefore of limited value for diagnosis. Independent checks of amplitude and damping, and tests with changing speed on rotors with many blades, would add more.

\section{Diagnostics and Prognostics}\label{sec:diag}

This section uses the following three terms strictly in these senses: detection establishes that damage exists, localisation identifies the blade or stage, and severity expresses the size of the damage. Prognosis estimates the remaining life.

\subsection{Model-Based Diagnosis}

Reduced-order models (ROMs) make damaged bladed discs tractable. Early models exploited nominal system modes \cite{yang2001reduced}, and later ones represent a blade with large geometric change \cite{madden2012reduced,lim2007compact} or a crack \cite{marinescu2011reduced}. Frequencies were reproduced to within 0.03\% of the full FE model for a blisk with one blade missing half of its mass \cite{madden2012reduced}. Recent formulations cover rubbing and impact transients at a small fraction of the cost of the full model \cite{broski2026bladed}. These verifications compare a ROM with its parent model, so they measure reduction error and not the ability to represent a real blade.

The inverse problem is harder. In a simulated blisk with a crack of 37.5\% of the chord, the first two mode families could not separate the crack from a change of mistuning \cite{jung2012detection}. Separation required the tenth family and several displacement components at each tip, which BTT does not provide in practice. For a crack that extends to about 23\% of the chord, computed shifts were 0.5 to 1.7\% in two modes and close to zero below 6\% of the chord \cite{saito2009efficient}. In a shaft and disc model, a crack of 20\% of the thickness lowered a blade frequency by 1.8\%, whereas the healthy model differed from its FE reference by up to 2.26\% \cite{wu2025vibration}. A model that has not been updated on the actual rotor cannot therefore be the baseline.

Tracking against a measured baseline avoids this limitation. In steam turbines, more than 30 blades were flagged from frequency changes and all were found cracked, while some smaller cracks had not been flagged \cite{kumar2023detection}. The method identified the mistuning of the coupled row at constant speed. The peak frequency of single blades, by contrast, was inconsistent between two successive records of two minutes. In another unit, one blade drifted by about 0.7 Hz, equivalent to about 0.55\%, and inspection confirmed a root crack \cite{techy2022turbine}. The FE model overestimated the length of the crack, and five blades with cracks that probably predated the sensors were missed. On a research compressor, a modal indicator combining all blades flagged a blade that had been fatigued on a shaker between rotating tests. Its frequency at rest had fallen by 0.26\%, with no visible crack \cite{chai2026blade}. One step earlier, a healthy blade had crossed the threshold. The peak frequency of single blades again gave no consistent trend, because disc modes lay within about 5 Hz of one another.

Other indicators use amplitude and static position. In a development turbofan, three of 73 turbine blades showed about half of the run-up amplitude during run-down, changed their static lean by about 0.76 mm, and were later found cracked \cite{madhavan2014vibration}. In a compressor rig, the onset of a crack appeared as a drop in amplitude on the cracked blade and a drop in frequency on all blades \cite{bouchain2019blade}. Cracks in the disc of a Spey fan were followed from the static displacement of the blades to 3531 cycles, and the test was stopped with less than 500 cycles of predicted life \cite{chana2011disk}. Those cracks grew from starter flaws of 25.4 mm, and the blades at the cracked slots were the least reliable indicators, because they moved in their slots.

Experience with FOD detection dates from seeded engine tests. The permanent displacement of the tips after an ice impact exceeded the measurement noise \cite{tappert2001autonomous}, and the developers rated the detection of impacts and bent blades as feasible and crack precursors from resonance as uncertain \cite{vonflotow2000health}. A later algorithm targeted impact transients with undersampled data, but the impact was added numerically to rig records \cite{wu2018foreign}. Shaft torsion offers an alternative that needs no opening in the casing. Cuts of 25 and 50\% of the depth shifted a torsional index by 0.7 and 2.0\% on a five-blade bench, but rotation was not demonstrated \cite{xie2022blade}. Bearing damage can also appear in blade response, as filings added to the oil filter of an engine bearing raised the variance of the blade signals before clearance changed \cite{rzadkowski2016analysis}.

\subsection{Diagnosis of Rubbing and Blade Loss}

Blade loss has the only field evidence based on casing vibration. In an industrial gas turbine, a neural network was fed with components extracted from the casing signal. It raised alarms from the start of the last operating phase, 10 minutes before the fracture was completed, whereas the installed alarm never tripped \cite{feng2023gas}. In a second event, the energy ratio between the sidebands and the blade passing frequency located the damaged stage to one of two with equal blade counts \cite{hu2025fault}. The velocity peaked at 17.7 mm/s against a shutdown limit of 20 mm/s, so the conventional alarm again remained silent. Both studies rest on one recorded field event, without a false alarm rate. The sign of the change is not a reliable indicator, given that two fractures of the same impeller type lowered and raised the 1X level, respectively \cite{chen2025analysis}. In a simulation of blade loss on a rig-scale model, the casing acceleration peaked at about 17 times its steady value without rubbing and 3.6 times with it \cite{wang2019prediction}. The event is thus detectable in principle, but only after the loss.

For rubbing, indicators based on rotor motion follow contact in simulation and on rigs \cite{qi2026research,zhou2025diagnosis}. A phase indicator detected six short contacts on an engine-like rig, of which the overall vibration level showed four \cite{zhou2025diagnosis}. On an engine driven at 3000 rpm, clearance statistics marked the start and the end of contact \cite{wang2025novel}. The last two studies use a block pressed against the blades at one speed, and none of the three reports detection rates.

\subsection{Data-Driven Diagnosis}\label{sec:ml}

Data-driven studies report high accuracies on small experiments. A network trained on simulated tip timing images recognised cracks with an accuracy of 100\% in simulation, and its experimental check covered about four blade cases \cite{pan2025breathing}. On a bench disc, a network located cracks with 91.6\% accuracy and estimated their depth with 88.2\% \cite{zhu2023blade}. Clustering of frequency and offset separated two faulty blades from six healthy ones, apart from two outlying points \cite{wu2020hybrid}. A domain adaptation method for a small compressor reported an average of 95.06\% between speeds, although the mean of the twelve values in its table is 93.39\% \cite{ding2024novel}. A cointegration approach designed to remove the influence of speed was reported to detect a root cut of 0.9 mm, without a detection rate and with different blades as the healthy and the damaged case \cite{chen2024iteratively}.

Flow instabilities are better suited to supervised learning, because rigs can produce them repeatedly. A network fed with casing pressure warned of compressor stall 298 to 349 ms in advance \cite{quan2024detection}. A rule that combines the amplitude with the scatter of the vibration phase between revolutions flagged surge from BTT and avoided a false alarm at a resonance, although the alarm coincided with the onset \cite{wang2026bladeb}. For flutter, features from one casing accelerometer separated the two states on a turbofan, without an automatic threshold \cite{viswanatharao2021gas}. Rubbing features based on the correlation between successive revolutions of each blade were shown in one bench run \cite{wu2024digital}.

The way data are divided limits what these accuracies mean. Windows cut from one recording and assigned at random to training and test sets are nearly copies of each other, so the result does not describe an unseen blade or machine. This practice is documented mainly in the UAV studies of \cref{sec:prop}. For the blade studies above, the division is not stated \cite{zhu2023blade}, the same blades appear at the training and test speeds \cite{ding2024novel}, or training and test images come from the same model \cite{pan2025breathing}. No study was found that quantifies the resulting bias. A review of deep learning for rotating machinery criticised the most used bearing dataset for the same reason, since it holds only 12 truly distinct signals. The same review found no study applicable to critical machines with few or no fault examples \cite{matania2024systematic}. Another review named the lack of labelled faults as the main obstacle to industrial use \cite{lei2020applications}. For images of blades at rest, the mean average precision of one model fell from 84.9\% on simulated to 54.4\% on real borescope images, although a second model showed no such drop \cite{abdulrahman2023aero}. For blades in rotation, no comparable test of transfer to an engine was found.

\subsection{Hybrid Methods and Digital Twins}\label{sec:twin}

Physics can enter the learning problem through the data, the architecture, or the loss function \cite{karniadakis2021physics}. In bladed discs, it has so far entered mainly through surrogates that predict the response of a mistuned disc from known blade properties. Amplification factors were reproduced to within 1.6\% for one test pattern \cite{kelly2023physics}, and other networks attained mean errors of 1.45 to 2.67\% \cite{fan2025physics,su2026explainable}. One of them identified the blade with the largest response with an error rate of 15.89\% \cite{fan2025physics}. A surrogate for fan blade stress performed better on average without its physics-based resonance layer than with it \cite{zhang2026raphy}. These works address the forward problem, in which the mistuning or the loading is an input. Monitoring needs the inverse. Hybrid prognosis at engine level has progressed further, with calibrated model parameters reducing the error of remaining life by 12 to 47\% on simulated gas path data \cite{ariaschao2022fusing}.

The digital twin was introduced as a model of an individual aircraft, as built, updated through its service life \cite{tuegel2011reengineering}. Works on blades use the term more loosely. One twin of a blisk provides simulated rubbing data, and its update from tip timing is described but not demonstrated \cite{wu2024digital}. Another is a statistical description of the geometry measured on compressor blisks similar to the rotor analysed, which serves to propagate manufacturing scatter to aerodynamic damping \cite{gambitta2022digital}. A third updates crack growth on a non-rotating specimen from images, and the predicted life was within 0.96\% of the test after three updates \cite{tian2025digital}. This last work satisfies the definition, but it involves neither rotation nor vibration measurement. No blade twin was found that has been updated from vibration data on a running engine.

\subsection{Prognosis}

Prognosis from blade vibration requires amplitude, stress conversion, material state, and a load history, and each adds uncertainty. For one stall event on a transonic compressor, the life consumed was estimated at about 97, 20, or 4\%, according to the assumption made about the amplitude between samples \cite{kharyton2014using}. That range arises from processing alone. Crack growth under low cycle fatigue was predicted for the Spey disc, with bounds nearly as wide as the estimate itself at one point of the spin-pit test \cite{chana2011disk}. Material models are more precise in the laboratory, where a calibrated damage model predicted the fatigue strength of peened specimens to within 5\% \cite{sun2025predicting}.

Service experience exists for one aero-engine. Between 1979 and 1991, 27 first-stage compressor blades broke in ten SO-3 engines, and eddy current inspection detected none of the cracks in advance \cite{witos2008modal}. A diagnostic system based on BTT entered service on this engine in 1993 and was used at overhaul from 1997. After fifteen years, its developers claimed a safe margin of more than 50 hours of operation after the first symptoms, under normal loading \cite{witos2008modal}. The overhaul rule in use required a drop of 3 Hz, which represented a crack of 2 to 10 mm. Two observations complicate such a rule. The first bending frequency rose by 0.5 to 1 Hz before it fell, and the symptoms halved within 12 hours of shutdown because the crack closed. A check on a cold engine may therefore miss a crack that is visible in operation. The claim is not accompanied by detection statistics, but it is the only first-hand statement of operational use on a named aero-engine that was found.

\subsection{Assessment}

Tracking of each blade against its own record has the strongest support, since it is the only approach with recorded detections of cracked blades in service, although on steam turbines. Supervised learning remains at simulation or bench level for cracks, and model inversion has reached service only on steam turbines \cite{kumar2023detection}. No approach has a detection rate and a false alarm rate established as a function of damage size, and prognosis inherits the uncertainty of the amplitude from which it starts.

\section{Propellers, Open Rotors, and UAV Rotors}\label{sec:prop}

Propellers and open rotors differ from ducted rows in ways that matter for monitoring. They have few blades, large pitch changes, a strong once-per-revolution load in inclined flow, and no casing to carry sensors. Air loads also influence their dynamics more strongly, as open rotor blades have a mass ratio of about 20, against about 100 for titanium turbomachinery blades \cite{stapelfeldt2016investigation}.

\subsection{Manned Aircraft}

Published work on manned aircraft concerns design more than monitoring. A front rotor of a contra-rotating open rotor model fluttered in its first torsion mode at low advance ratio, and computations reproduced the mode and the onset \cite{stapelfeldt2016investigation}. In simulations of a five-bladed turboprop propeller, blade elasticity removed the whirl flutter predicted with rigid blades from the speed range studied \cite{koch2024including}. The wing of a hybrid-electric regional aircraft became about 2\% heavier when whirl flutter was included as a constraint \cite{wang2025preliminary}. These results indicate that a change of blade stiffness or of mount stiffness affects the stability of the whole installation, which gives monitoring a purpose beyond blade integrity.

Measurements at blade level are scarce. The largest set found comes from the flight tests of a propfan with eight blades of variable pitch, with up to 30 active strain gauges on five blades \cite{little1989propfan}. The response was dominated by the load at once per revolution and depended strongly on the inflow angle. On the hub of a light aircraft, cameras measured in flight a bending deflection of about 12 mm and an elastic twist of up to about 0.7\textdegree{}. The frame rate gave about one image per turn and did not resolve vibration \cite{boden2016flight}. Eddy current sensors have monitored clearance on a ducted propfan with variable blade angle \cite{borovik2020single}. No paper was found that detects blade damage on a manned propeller or open rotor from vibration. A review of faults in electric aircraft propulsion found no work that relates faults to the coupling between motor and propeller on larger aircraft \cite{milfont2025fault}.

\subsection{Unmanned Aerial Vehicles}

For small UAVs, the literature is large and recent. The usual sensor is the inertial unit of the flight controller, and the usual damage is a cut tip. Decision trees and support vector machines on a hexarotor reached mean accuracies of 88 to 97\% over random splits \cite{baldini2023real}. An earlier study took the correct decision on the presence of damage in about 85 to 89\% of the cases with the better two of three feature sets \cite{bondyra2017fault}. A combination of support vector machines and neural networks has since estimated the type, size, and position of the damage on a quadrotor. Cuts of 10 mm or more were classified correctly in 87.5 to 99.6\% of samples, while single cuts of 5 mm were recognised in 57.32\% \cite{pose2025propeller}. Without learning, a physical estimator of imbalance identified the faulty propeller in flight on three vehicles. It needed from about 15 s to more than 100 s to converge and estimated the imbalance only to the order of magnitude \cite{ghalamchi2020real}. On an 8.5 kg delivery vehicle, the smaller cut could be separated from the healthy state in hover only when the reference matched the flight condition \cite{rao2026real}.

Other sensors include microphones on board \cite{bondyra2022acoustic}, sound level meters \cite{iannace2019fault}, acoustic cameras \cite{steinhoff2024development}, gyroscopes \cite{elshaar2025uav}, a vibrometer on the ground \cite{ismail2025offboard}, and pressure sensors along the arm \cite{jiang2025damage}. Structural modification of the arms improved the localisation of the damaged propeller from about 82 to 99\% on a test stand \cite{zhang2025metastructure}.

The results should be read with the reservations of \cref{sec:ml}. Seven of these studies divided pieces of the same recordings between training and test sets \cite{baldini2023real,bondyra2017fault,iannace2019fault,steinhoff2024development,zhang2025metastructure,yilmaz2026low,ismail2025offboard}, and only a few separated flights or recordings \cite{bondyra2022acoustic,pose2025propeller}. A review of acoustic diagnosis found independent splits in only 4 of 20 direct studies \cite{ali2026acoustic}. In one low-cost system, 146 of 180 windows were faulty, so a constant answer would achieve about 81\%, the level of one of the classifiers tested \cite{yilmaz2026low}. In three tethered runs, the first warning came about 30 to 180 s before blade failure, but the throttle increased with time and no undamaged run was made \cite{ozkat2024vibration}. A survey of UAV fault diagnosis recorded a fall from about 99\% in simulation to 85\% in experiments for one classifier \cite{puchalski2022uav}.

\subsection{Transfer to Larger Propulsors}

The signal used on small UAVs is the imbalance of a rigid rotor felt through the airframe. It indicates loss of mass and says little about stiffness, so a crack without loss of material would be difficult to observe. Slits and surface cracks of 10 mm have been flagged only in laboratory flights of small quadrotors \cite{elshaar2025uav,ismail2025offboard}. A scaling analysis showed that the imbalance signal falls with vehicle mass or remains constant, depending on the scaling law, and falls with the number of propellers \cite{ghalamchi2020real}. The methods of ducted rows do not transfer directly either, because a propeller has no casing for the probes. Candidate positions are the nacelle, the wing, or the hub, and each requires new work on arrival time with variable pitch, on telemetry, or on power supply. Research on distributed electric propulsion would benefit from blade-level vibration data on a propeller of representative size. Blade strain was measured in flight on a propfan of 2.74 m diameter in the 1980s \cite{little1989propfan}. To the best of the author's knowledge, no comparable data exist for a damaged blade or from BTT.

\section{Validation, Test Cases, Data, and Certification}\label{sec:valid}

\subsection{Validation Practice}

BTT is validated far better in frequency than in amplitude. Against strain gauges, frequencies agreed on average to about 0.04\% for most modes and 0.075\% for one mode on a turbine impeller in a hot vacuum rig \cite{maywald2015vacuum} and within 0.1\% on a blisk in vacuum \cite{xiao2024response}. The difference was between 0.10 and 0.81\% on a bladed disc with guide vanes and an optimised probe layout, but between 0.89 and 6.01\% with a conventional one \cite{zhao2026crlb}. A larger difference of 2.43\% was found for the torsion mode of a shrouded disc \cite{battiato2017forced}. Amplitude differences are larger. They were 1.02 to 4.54\% in a vacuum spin rig \cite{battiato2017forced} and up to 7.1 or 9.6\% on a flat bladed disc, depending on the amplitude formula \cite{rigosi2017synchronous}. In strain on a high-speed rotor, they were 9.53 to 11.66\% with the optimised layout and 11.50 to 21.23\% with a conventional one \cite{zhao2026crlb}. For the ECL5 fan, gauges, BTT, and a camera agreed within 4\% of the scope limit, the allowable HCF amplitude \cite{brandstetter2025ecl}. With measured amplitudes of 15 to 20\% of that limit, the relative difference in the worst case is of the order of 20 to 27\%.

Many other studies use a second BTT method, a numerical model, or repeatability as the reference. Agreement between two algorithms that share probes, arrival times, and an OPR signal cannot reveal a common error. The conversion of deflection to stress adds a further step, in which FE factors deviated by 1 to 37\% from the experiment before correction \cite{schafferus2026unified}. The comparison itself needs care, because mode shape directions at the tip deviated by up to 13\textdegree{} from the FE prediction \cite{brandstetter2025ecl}. Numerical simulators \cite{mohamed2020experimentally,chen2025development} allow controlled tests of algorithms, provided that they are not presented as experimental validation.

\subsection{Test Cases and Data}

Several facilities now publish detailed aeroelastic results. The ECL5 fan was designed as an open test case with a composite ultra-high bypass ratio rotor \cite{pages2022uhbr}, and measurements of its tuned and mistuned builds have followed \cite{brandstetter2024experiments,brandstetter2025ecl}. The stability computed before the tests predicted one unstable case \cite{pages2022uhbr}, whereas non-synchronous vibration occurred in three modes \cite{brandstetter2024experiments}, which demonstrates the value of such a case. A second open case, the Darmstadt transonic compressor, provides damping and forced response from BTT \cite{klausmann2024darmstadt}. The Purdue compressor has provided a long series on forced response, mistuning, and sweep effects \cite{besem2016mistuned,murray2015detection,hall2024identification,leng2026transient,leng2025experimental}. Further facilities include a transonic fan with slotted disc \cite{cusator2024development} and vacuum rigs with air jet or piezoelectric excitation \cite{dsouza2020new,xiao2024response}.

Open rigs differ from open data. Access to the ECL5 case is offered to research institutes and requires registration and, at least for international researchers, negotiation \cite{pages2022uhbr}. Results from tests with industrial partners are often normalised \cite{corral2019flutter,bouchain2019blade,holzinger2016self,dsouza2020new}. The successor of one of the most widely used public datasets in engine prognosis contains simulated gas path signals of 128 units and no vibration signal \cite{ariaschao2021aircraft}. Public recordings were found for small UAVs, several of airframe motion or vibration \cite{pose2025propeller,alhaddad2025multiaxial} and one of sound \cite{bondyra2022acoustic}, and for a laboratory rotor with five blades, three of which were tracked by cameras \cite{gwashavanhu2024stereoscopic}. The author is not aware of any public BTT dataset with a confirmed blade crack, so crack diagnosis cannot at present be compared on common data.

\subsection{Certification}\label{sec:cert}

Certification specifications address blade vibration as a survey during development. Under paragraph 650 of the Certification Specifications for Engines (CS-E), the engine must undergo surveys, by test or by a combination of test and validated analysis, to establish that vibration is acceptable over the declared flight envelope \cite{easacse}. The surveys extend to 103\% of the maximum permitted speed for ratings of two minutes or longer, cover flutter and inlet distortion, and require suitable stress margins to the endurance limit. The corresponding rule of the United States, Title 14 of the Code of Federal Regulations (CFR), section 33.83, has the same structure \cite{cfr3383}. Neither text requires vibration monitoring of blades in service. The certification of propellers follows separate specifications, which are outside the scope of this section.

Two other rules concern monitoring in operation. For turbojet aeroplanes, 14 CFR 25.1305 requires an indicator of rotor system unbalance, which does not monitor the blades themselves \cite{cfr251305}. For large rotorcraft, CS 29.1465 covers the vibration health monitoring of rotors and rotor drive systems, which must provide a reliable means of early detection of the failure modes monitored \cite{cs29}. Its acceptable means of compliance describe how such monitoring can support airworthiness, and the guidance gives target values, such as fewer than 10\textsuperscript{-3} false alarms per fleet flight hour \cite{cs29}. The rule does not cover engine blades, but it shows how credit could be defined for them.

The acceptable means of compliance to CS-E 650 already admit BTT. Strain gauges are described as the most common basis for vibratory stress, and time-of-arrival sensors as an alternative if they are properly calibrated and their capabilities are understood \cite{easacse}. The conversion from tip displacement to stress needs frequencies, mode shapes, and modal stress distributions, and must be shown to be accurate or conservative. Data for modes whose tip displacement is insensitive to stress in critical areas should not be used. These conditions coincide with the weaknesses identified in this review, namely amplitude, stress conversion, and probe position. The published studies do not show how applicants meet them. According to one industrial account, the remaining differences between BTT and strain gauges are usually included in the safety margins when the data are used for certification \cite{russhard2015rise}. The guidance applies to surveys on development engines and gives no credit to a system that monitors blades in service.

The same document notes that low-level vibration caused by a fault, such as the loss of an aerofoil tip, may not be recognised as a fault and may escalate \cite{easacse}. The two industrial events in which the casing alarm did not trip are comparable, although the vibration in one of them reached 89\% of the shutdown limit and neither machine falls under CS-E \cite{feng2023gas,hu2025fault}. The military handbook MIL-HDBK-1783B gives a design target for HCF failure below 10\textsuperscript{-7} per engine flight hour for each stage \cite{milhdbk}. None of the monitoring methods found has been assessed against a target of this kind, and the detection and false alarm probabilities needed for it are missing. A review of engine health management noted that software which alerts the crew or acts through the engine control enters the flight-critical class \cite{volponi2014gas}, which affects methods based on learning in particular.

\section{Discussion}\label{sec:disc}

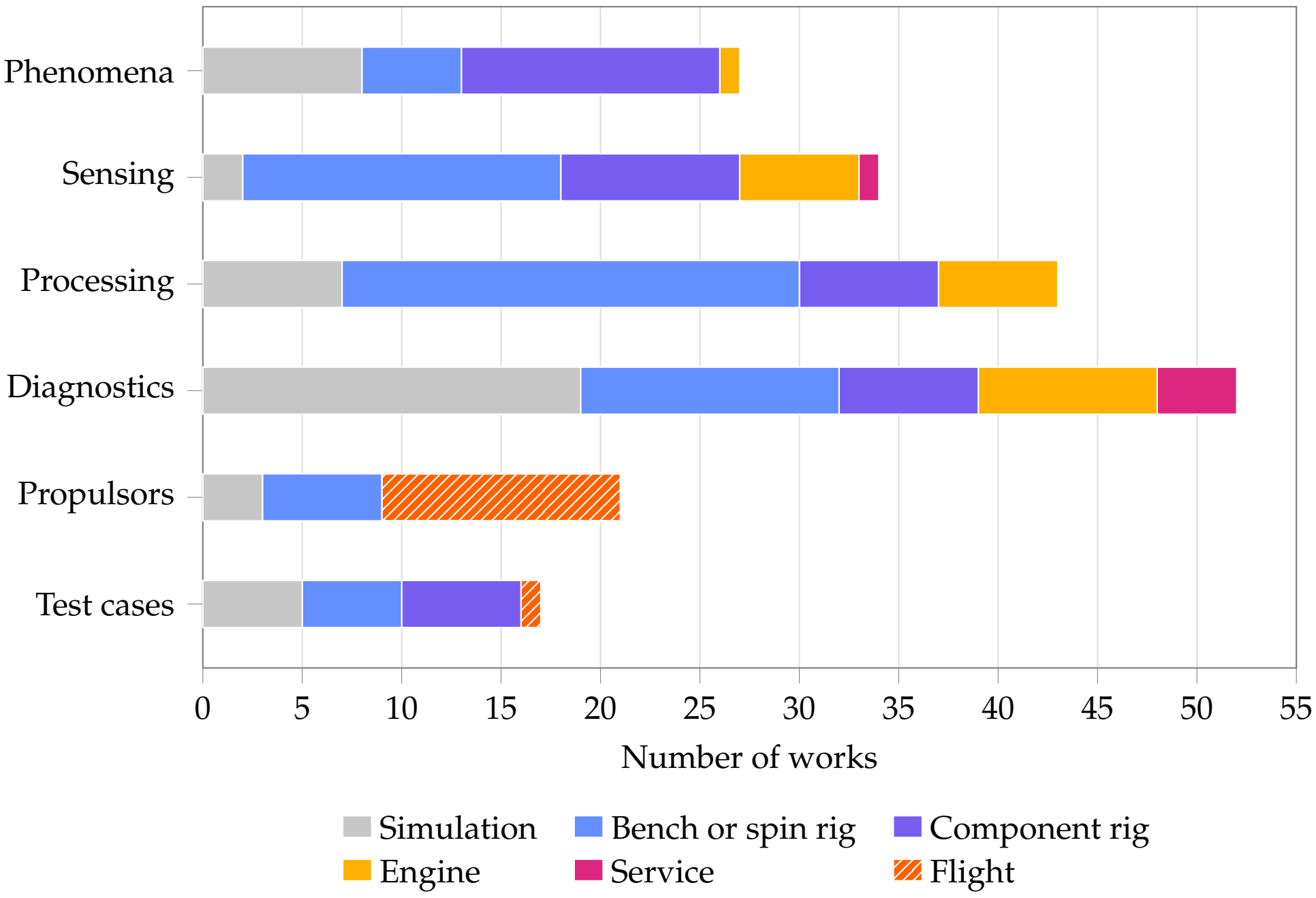
\begin{figure}[!htp]
\centering
\begin{tikzpicture}[every node/.append style={font=\small}]
\begin{axis}[xbar stacked,width=12.2cm,height=8cm,bar width=13pt,xmin=0,xmax=55,xlabel={Number of works},symbolic y coords={Test cases,Propulsors,Diagnostics,Processing,Sensing,Phenomena},ytick=data,enlarge y limits=0.12,legend style={at={(0.5,-0.2)},anchor=north,legend columns=3,draw=none,/tikz/every even column/.append style={column sep=8pt}},legend cell align=left,xmajorgrids,grid style={gray!25},axis line style={gray},tick align=outside,ytick pos=left,xtick pos=bottom,font=\small]
\addplot[fill=gray!45,draw=white]coordinates{(8,Phenomena)(2,Sensing)(7,Processing)(19,Diagnostics)(3,Propulsors)(5,Test cases)};
\addplot[fill=cA,draw=white]coordinates{(5,Phenomena)(16,Sensing)(23,Processing)(13,Diagnostics)(6,Propulsors)(5,Test cases)};
\addplot[fill=cB,draw=white]coordinates{(13,Phenomena)(9,Sensing)(7,Processing)(7,Diagnostics)(0,Propulsors)(6,Test cases)};
\addplot[fill=cE,draw=white]coordinates{(1,Phenomena)(6,Sensing)(6,Processing)(9,Diagnostics)(0,Propulsors)(0,Test cases)};
\addplot[fill=cC,draw=white]coordinates{(0,Phenomena)(1,Sensing)(0,Processing)(4,Diagnostics)(0,Propulsors)(0,Test cases)};
\addplot[fill=cD,draw=white,postaction={pattern=north east lines,pattern color=white}]coordinates{(0,Phenomena)(0,Sensing)(0,Processing)(0,Diagnostics)(12,Propulsors)(1,Test cases)};
\legend{Simulation,Bench or spin rig,Component rig,Engine,Service,Flight}
\end{axis}
\end{tikzpicture}
\caption{Highest test level at which each of the 194 original works read shows data, by main topic. Component rig: compressor, turbine, fan, or turbocharger rig; engine: ground test or engine-level bench. Numerical works in which measured data serve only as a check or an illustration are counted as simulation.\label{fig:maturity}}
\end{figure}

\cref{fig:maturity} classifies the 194 original works read by the highest test level at which they show data. Bench and spin rigs account for 68 of them, simulation for 44, and component rigs for 42. Twenty-two contain data from an engine or from an engine-level bench, some of them electrically driven or not aero-engines. Five contain data recorded on machines in service, all steam or industrial gas turbines \cite{feng2023gas,kumar2023detection,techy2022turbine,hu2025fault,yu2016distributed}. One manufacturer reported tip timing on the compressors of more than 100 heavy-duty gas turbines. It showed one tip loss, confirmed by inspection, but gave no detection statistics \cite{yu2016distributed}. Thirteen works report flight data, eleven of them on small UAVs.

Operational use is also stated without data. The use of BTT on the SO-3 is the only specific case known to the author on an aero-engine \cite{chen2021comprehensive,witos2008modal}. For the F-35, a paper of 2011 stated that an eddy current sensor monitors the fan blades. It gave neither the method nor results, and added that BTT had yet to enter service \cite{millar2011turbomachinery}. More generally, a survey of 1998 described single-probe tip timing as widely used for the safety monitoring of turbomachines, both during development and in service \cite{heath1998survey}. For one work on industrial machines, the source does not state whether the data came from a test bed or from the field \cite{kharyton2017discussion}. The count of five is therefore a lower bound that describes the open literature known to the author, not the state of practice.

The distribution is uneven across the stages. Signal processing is concentrated on spin rigs with few, simple, and well-instrumented blades, whereas diagnosis has the largest number of simulation studies. The step to an engine changes several conditions at once, namely blade count, tip speed, temperature, casing motion, speed variation, and access for probes. An algorithm verified only on a flat-bladed disc in vacuum has not been tested against any of them.

\subsection{Detectability of Damage}\label{sec:detect}

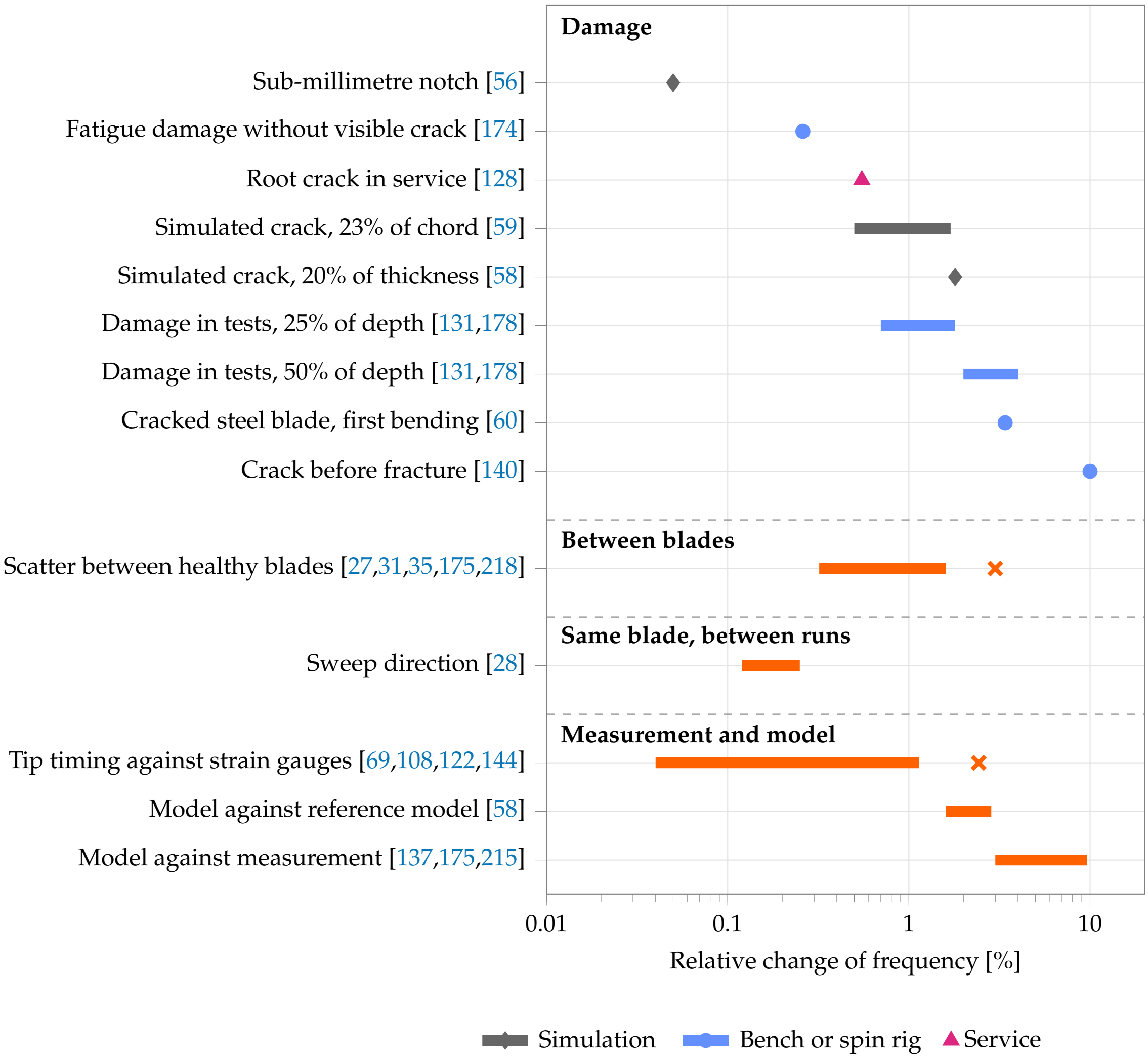
\begin{figure}[!htp]
\centering
\begin{tikzpicture}[every node/.append style={font=\small}]
\begin{axis}[xmode=log,xmin=0.01,xmax=20,ymin=0.3,ymax=18.6,width=9.4cm,height=13.2cm,xlabel={Relative change of frequency [\%]},xtick={0.01,0.1,1,10},xticklabels={0.01,0.1,1,10},ytick={1,2,3,5,7,9,10,11,12,13,14,15,16,17},
yticklabels={{Model against measurement \cite{wang2020novel,madhavan2014vibration,xiao2024response}},{Model against reference model \cite{wu2025vibration}},{Tip timing against strain gauges \cite{li2025esprit,maywald2015vacuum,battiato2017forced,zhao2026crlb}},{Sweep direction \cite{leng2026transient}},{Scatter between healthy blades \cite{corral2019flutter,besem2016mistuned,dsouza2020new,fan2025experimental,madhavan2014vibration}},{Crack before fracture \cite{zhang2026velocity}},{Cracked steel blade, first bending \cite{witos2008modal}},{Damage in tests, 50\% of depth \cite{pan2025breathing,xie2022blade}},{Damage in tests, 25\% of depth \cite{pan2025breathing,xie2022blade}},{Simulated crack, 20\% of thickness \cite{wu2025vibration}},{Simulated crack, 23\% of chord \cite{saito2009efficient}},{Root crack in service \cite{techy2022turbine}},{Fatigue damage without visible crack \cite{chai2026blade}},{Sub-millimetre notch \cite{hanschke2017effect}}},
grid=major,grid style={gray!22},axis line style={gray},tick align=outside,ytick pos=left,xtick pos=bottom,font=\small,clip=false,legend style={at={(0.36,-0.14)},anchor=north,legend columns=4,draw=none,/tikz/every even column/.append style={column sep=6pt}},legend cell align=left]
\addplot[draw=gray!80!black,line width=4pt,mark=diamond*,mark size=3.2pt,mark options={line width=0.4pt,fill=gray!80!black,draw=gray!80!black}]coordinates{(0.05,17)};
\addplot[draw=cA,line width=4pt,mark=*,mark size=2.6pt,mark options={line width=0.4pt,fill=cA,draw=cA}]coordinates{(3.4,10)};
\addplot[only marks,mark=triangle*,mark size=3.4pt,cC]coordinates{(0.55,15)};
\addplot[only marks,mark=*,mark size=2.6pt,cA,forget plot]coordinates{(0.26,16)};
\addplot[only marks,mark=*,mark size=2.6pt,cA,forget plot]coordinates{(10,9)};
\legend{Simulation,Bench or spin rig,Service}
\addplot[only marks,mark=diamond*,mark size=3.2pt,gray!80!black]coordinates{(1.8,13)};
\addplot[line width=4pt,gray!80!black]coordinates{(0.5,14)(1.7,14)};
\addplot[line width=4pt,cA]coordinates{(0.7,12)(1.8,12)};
\addplot[line width=4pt,cA]coordinates{(2.0,11)(4,11)};
\addplot[line width=4pt,cD]coordinates{(0.32,7)(1.6,7)};
\addplot[only marks,mark=x,mark size=3.4pt,line width=1.6pt,cD]coordinates{(3,7)};
\addplot[line width=4pt,cD]coordinates{(0.12,5)(0.25,5)};
\addplot[line width=4pt,cD]coordinates{(0.04,3)(1.14,3)};
\addplot[only marks,mark=x,mark size=3.4pt,line width=1.6pt,cD]coordinates{(2.43,3)};
\addplot[line width=4pt,cD]coordinates{(1.6,2)(2.85,2)};
\addplot[line width=4pt,cD]coordinates{(3,1)(9.6,1)};
\draw[gray,dashed](axis cs:0.01,8)--(axis cs:20,8);
\draw[gray,dashed](axis cs:0.01,6)--(axis cs:20,6);
\draw[gray,dashed](axis cs:0.01,4)--(axis cs:20,4);
\node[anchor=west,font=\small\bfseries,inner sep=1pt]at(axis cs:0.0115,18.1){Damage};
\node[anchor=west,font=\small\bfseries,inner sep=1pt]at(axis cs:0.0115,7.6){Between blades};
\node[anchor=west,font=\small\bfseries,inner sep=1pt]at(axis cs:0.0115,5.6){Same blade, between runs};
\node[anchor=west,font=\small\bfseries,inner sep=1pt]at(axis cs:0.0115,3.6){Measurement and model};
\end{axis}
\end{tikzpicture}
\caption{Relative changes of blade frequency reported for damage, with the effects that compete with them. 
Orange marks show the competing effects, without distinction of test level. Crosses mark single larger values outside the bar, and the numbers in brackets give the sources. 
\label{fig:shift}}
\end{figure}

\cref{fig:shift} collects the frequency changes reported for blade damage and the effects that compete with them. The changes range from about 0.05\% for a computed sub-millimetre notch to about 10\% shortly before fracture. As they come from simulation, benches, rigs, and one steam turbine in service, they do not form a detection curve. Damage of up to about 25\% of the depth, thickness, or chord produced changes of at most about 2\%.

Two kinds of competing effect must be kept apart. Differences between healthy blades have standard deviations of 0.32 to 1.6\% \cite{corral2019flutter,besem2016mistuned,dsouza2020new,fan2025experimental}, with a total range of about 6\% in one rotor \cite{corral2019flutter}. They limit any method that compares blades with each other or with a common threshold on the frequency itself. They do not limit a method that follows each blade against its own baseline, for which the relevant quantity is the repeatability between runs. In service, a drift of about 0.55\% in one steam turbine blade was identified, although it is smaller than the scatter between blades in several rotors \cite{techy2022turbine}. Three consequences follow.

First, a common threshold on the frequency itself is not suitable for early damage. A common limit on the change of each blade from its own baseline remains possible, and systems in service use such a limit \cite{kumar2023detection,witos2008modal,yu2016distributed}. Such a limit must be small enough, since the rule of a 3\% drop, tested by Pan et al. \cite{pan2025breathing}, missed cracks with a depth ratio of up to 0.3 in simulation. Each blade must be its own reference, and a model that has not been updated cannot provide it, since frequencies from FE models differed from measurements by 3 to about 10\% \cite{wang2020novel,madhavan2014vibration,xiao2024response}.

Second, the smallest detectable shift is not established for aero-engine blades, because the repeatability of blade frequency is seldom quantified. In steam turbines, root cracks were detected from about 12\% of the neck thickness, whereas some of up to about 14\% were missed \cite{kumar2023detection}. The frequencies of two blades there varied by only about 0.02 Hz before the cracks grew \cite{kumar2023detection}, and signatures stayed stable over several restarts in another unit \cite{techy2022turbine}. By contrast, the sweep direction alone moved the peak by about 0.15\% on average and 0.25\% at most on one blisk, excluding three blades with a sudden jump \cite{leng2026transient}. The influence of temperature, throttle, and blade seating is rarely controlled. On one turbine impeller, the mistuning did not change with temperature or speed \cite{maywald2015vacuum}, so the deviation of a blade from the row average may be a more stable measure than its frequency. Centrifugal stiffening can still alter it on other rotors \cite{feiner2003mistuning}. Restarts and maintenance can interrupt the baseline as well. Spikes in the crack estimate on the Spey disc after start-up were attributed to probable reseating of the blades \cite{chana2011disk}. The replacement of blades left twelve adjacent steam turbine blades with almost no mistuning, after which they fluttered and one was found cracked \cite{techy2022turbine}. Monitoring at the first run after a rebuild is hence useful in itself, to verify the mistuning pattern and to restart the baseline.

Third, frequency should not be the only quantity. Changes of static position, of amplitude at a given crossing, of nonlinearity, and of the pattern of neighbouring blades were informative in tests with confirmed cracks or fatigue damage \cite{bouchain2019blade,madhavan2014vibration,witos2008modal,chai2026blade}. None of them has been assessed statistically.

FOD is a separate case. In a numerical study of one compressor blade, sub-millimetre notches reduced the fatigue strength by up to 37.6\%, while most frequency changes stayed within $\pm$0.05\%, near the lower end of the measurement differences in \cref{fig:shift} \cite{hanschke2017effect}. Vibration can reveal the impact or a bent blade, but the severity of small damage must be determined by inspection. A monitoring system should hence be designed to trigger the inspection, not to replace it.

\subsection{Sensors, Methods, and the Decision They Support}

\cref{tab:decision} relates the decision to be taken to the measurement, the evidence, and what is still missing. Protection against flutter and NSV needs the amplitude of all blades within a fraction of a second. Simple BTT quantities are better suited to this purpose than spectral reconstruction.

\begin{table}[!htp]
\caption{Decisions supported by blade vibration monitoring, with the measurement, the highest level of evidence found, and the missing evidence.\label{tab:decision}}
\footnotesize
\setlength{\tabcolsep}{4pt}
\renewcommand{\arraystretch}{1.25}
\begin{tabularx}{\textwidth}{@{}>{\raggedright\arraybackslash}m{2.8cm}>{\raggedright\arraybackslash}X>{\raggedright\arraybackslash}X>{\raggedright\arraybackslash}X@{}}
\toprule
\textbf{Decision} & \textbf{Measurement} & \textbf{Highest level found} & \textbf{Missing evidence}\\
\midrule
Protect against flutter and NSV & BTT amplitude of all blades; casing pressure or vibration & Engine ground test, flutter, from casing vibration \cite{viswanatharao2021gas}; compressor rigs, NSV, from strain gauges and casing pressure \cite{wang2024experimental,cheng2024non} & Alarm threshold, warning time, false alarm rate\\
Inspect after an impact & Static tip position & Engine ground test \cite{tappert2001autonomous}; in service, industrial gas turbine \cite{yu2016distributed} & Severity of small damage\\
Inspect for cracks & Frequency, amplitude at resonance, and static position of each blade & In service, steam turbines \cite{kumar2023detection,techy2022turbine}; engine ground test \cite{madhavan2014vibration} & Detection rate against crack size, repeatability\\
Protect against rubbing & Casing vibration at BPF with sidebands; clearance & Engine ground test, single run \cite{guo2015study}; rotor rigs \cite{zhou2025diagnosis,zhou2026vibration} & Detection and false alarm rates, alarm threshold\\
Accept the first run after a rebuild & Mistuning pattern and frequency of each blade & In service, one steam turbine, after blade replacement \cite{techy2022turbine} & Repeatability after reassembly, acceptance limit\\
Shut down after blade loss & Casing vibration at 1X and BPF & In service, industrial gas turbines \cite{feng2023gas,hu2025fault} & False alarm rate over healthy operation\\
\bottomrule
\end{tabularx}
\end{table}

For crack tracking, the permissible delay depends on the interval between the first detectable change and failure. That interval was a few minutes for a blisk under sustained excitation in a spin rig \cite{zhang2026velocity}, whereas more than 50 hours under normal loading was claimed for a compressor blade in service \cite{witos2008modal}. If a crack grows under a resonance that is excited continuously, tracking after each flight may be too late, and the amplitude itself must be limited. Two sources of data are available. Resonance crossings give a strong signal but must be compared at equal sweep rates, whereas the response to broadband excitation at constant speed supported the detections in steam turbines \cite{kumar2023detection,techy2022turbine}. In both cases, the coupled row should be identified instead of the peak of each blade when the coupling through the disc is not negligible \cite{kumar2023detection,chai2026blade}.

For blade loss, casing vibration is a candidate, on the evidence of two events, if the logic considers the change in the 1X and blade passing components rather than the overall level. In flight, a false alarm could cause an unnecessary engine shutdown, a risk that the industrial machines do not share. The selection is also limited by the engine programme, because each added sensor must justify its cost, its weight, and the monitoring of its own health \cite{volponi2014gas}. Casing accelerometers are already fitted, whereas BTT requires openings in the casing, so its benefit must be shown for the decisions that accelerometers cannot support.

The literature seldom states the decision. Processing papers optimise frequency error at one operating point, although a diagnosis needs the probability that a change of a given size is detected and the rate of false alarms. To the best of the author's knowledge, no study of rotating aero-engine blades gave both quantities as a function of damage size. For inspection methods, MIL-HDBK-1783B tabulates initial flaw sizes for a 90\% probability of detection at 95\% confidence \cite{milhdbk}. Monitoring needs a comparable figure before it can be weighed against inspection. The statistical methods of inspection cannot be copied, because successive measurements by a fixed sensor are correlated, and models for dependent data are needed instead \cite{falcetelli2022probability}. The unit of the false alarm rate also matters. If a row of 40 blades is assessed once per flight with a false alarm probability of 10\textsuperscript{-4} per blade, one false alarm is expected every 250 flights for each engine. This figure assumes independent alarms. If cracks are rarer than the false alarm probability per blade and flight, most alarms of such a system would be false, even with a high probability of detection \cite{falcetelli2022probability}, and each would call for an inspection.

\subsection{Data and Learning}

ML does not remove the scarcity of faults. Failures are rare in safety-critical systems, so run-to-failure data are seldom available \cite{ariaschao2021aircraft}, and seeded fault trials are limited by their cost \cite{volponi2014gas}. Three uses are more promising than the classification of machined cuts. One is the detection of deviation from healthy behaviour with data from the monitored machine. Another is the learning of corrections that physics describes poorly, such as the relation between casing pressure and blade amplitude. Finally, surrogates can be used inside an inversion that estimates mistuning and its change. In each of them, training and test data should come from different blades, builds, or machines, and results on windows of one recording should not be reported as diagnostic accuracy.

\subsection{Recommendations}\label{sec:rec}

The gaps identified lead to the following recommendations, ordered by the time that they are likely to require.

In the short term, reporting practice can improve without new facilities:
\begin{itemize}
\item BTT studies should state the reference used for amplitude, the probe layout, the use of an OPR signal, the sweep rate, the uncertainty of the tip displacement, and the repeatability of blade frequency between runs;
\item Diagnostic studies should report the probability of detection as a function of damage size, with its confidence level, and the false alarm rate per blade and per flight or operating hour, over repeated healthy runs that include a rebuild;
\item Studies based on ML should divide the data by blade, build, or flight, and state the share of each class.
\end{itemize}

In the medium term, common evidence is required:
\begin{itemize}
\item A public BTT dataset with raw arrival times, strain gauges, and at least one fatigue crack grown in rotation and measured at intervals;
\item Round-robin comparison of algorithms on that dataset, with amplitude, damping, and stress as targets;
\item Combined tests of BTT, clearance, and casing pressure on one rotor through NSV, flutter, and rubbing;
\item Blade-level vibration measurements on a propeller of representative size, with variable pitch and known blade damage.
\end{itemize}

In the long term, the technology must be shown under engine conditions:
\begin{itemize}
\item Vibration measurement in a hot engine stage, against an independent reference;
\item Permanent installation over an overhaul interval, with records of sensor failures, false alarms, and the recovery of the baseline after maintenance;
\item Assessment of monitoring against the probabilities used for HCF design, so that the credit granted to it in certification or maintenance can be quantified.
\end{itemize}

\section{Conclusions}\label{sec:conc}

This review asked what vibration measurements can establish about the condition of rotating aero-engine blades, and how far each claim has been demonstrated. On the basis of 233 works, blade vibration can be measured on all blades of a row, and flutter, impacts, and some cracked blades have been identified in engine ground tests. Blade cracks and fractures have been identified from recorded service data only on steam and industrial gas turbines. The size of the smallest detectable damage and the false alarm rate have not been established for aero-engine blades. The main findings are as follows:
\begin{itemize}
\item Flutter and NSV can exceed fatigue limits or warning values within 8 s or less and need protection in real time, whereas cracks and FOD change blade frequencies by small amounts and need tracking of each blade;
\item BTT agrees with strain gauges in frequency to within about 1\% in most tests on rigs, with the best method or layout of each study. Amplitude agrees less well, with differences from about 1 to more than 20\% on rigs, and reconstruction methods can disagree by a factor of about two;
\item Small damage, up to about 25\% of the section, shifts blade frequencies by up to about 2\%, which is of the same order as the differences between healthy blades and makes a common threshold on absolute frequency unsuitable. Tracking of each blade is limited by the repeatability between runs, which is seldom reported. For FOD, computed notches reduced fatigue strength by up to 37.6\% with a frequency change mostly within $\pm$0.05\%, so vibration should trigger the inspection and not replace it;
\item Of 194 original works, at least five contain data recorded in service, all from steam or industrial gas turbines. Casing vibration revealed blade loss in two of these events, in which the conventional level alarm did not trip at fracture. Service use on an aero-engine is documented for one engine type, without detection statistics;
\item Several ML studies, mainly on UAVs, divide the same recordings at random between training and test sets, and studies on blades rarely test on unseen blades. Damage detection on propellers has been demonstrated only on small UAVs, mainly through imbalance, and no study was found for manned propellers or open rotors;
\item The acceptable means of compliance to CS-E 650 allow time-of-arrival sensors in vibration surveys during development, on conditions of calibration and stress conversion that the published studies seldom address. This acceptance does not extend to monitoring in service.
\end{itemize}

Future work should start from a public dataset with a fatigue crack grown in rotation, on which amplitude, damping, repeatability, and detection rates can be compared. Subsequent tests should combine BTT, clearance, and casing pressure on one rotor and extend them to hot stages and to propellers with variable pitch.

\vspace{6pt}

\authorcontributions{Conceptualisation, methodology, validation, formal analysis, investigation, resources, data curation, visualisation, writing---original draft preparation, writing---review and editing, project administration, funding acquisition, G.D. The author has read and agreed to the published version of the manuscript.}

\funding{The author is supported by grant JDC2024-055593-I funded by {MICIU/\allowbreak AEI/\allowbreak 10.13039/\allowbreak 501100011033} and by ESF+.}

\institutionalreview{Not applicable.}

\informedconsent{Not applicable.}

\dataavailability{No new experimental data were created in this study.}

\acknowledgments{The Department of Aerospace Engineering at the Universidad Carlos III de Madrid has been accredited as a Unit of Excellence ``María de Maeztu'', a distinction awarded by the Spanish State Research Agency for the period {01/01/2026--31/12/2031}.}

\conflictsofinterest{The author declares no conflicts of interest.}

\abbreviations{Abbreviations}{%
The following abbreviations are used in this manuscript:\\

\noindent
\begin{tabular}{@{}ll}
BPF & Blade passing frequency\\
BTT & Blade tip timing\\
CFR & Code of Federal Regulations\\
CS-E & Certification Specifications for Engines\\
EO & Engine order\\
FE & Finite element\\
FOD & Foreign object damage\\
HCF & High cycle fatigue\\
ML & Machine learning\\
NSV & Non-synchronous vibration\\
OPR & Once per revolution\\
ROM & Reduced-order model\\
UAV & Unmanned aerial vehicle
\end{tabular}
}

\appendixtitles{yes}
\appendixstart
\appendix
\section[\appendixname~\thesection]{Search Strings}\label{app:strings}

The strings are given as they were entered.

\subsection[\appendixname~\thesubsection]{OpenAlex}

\begin{enumerate}[labelwidth=1.6em,labelsep=2mm,leftmargin=!]
\item "blade tip timing" OR "tip timing" OR "non-intrusive stress measurement" OR NSMS
\item (casing OR shaft OR bearing) AND vibration AND blade AND (crack OR damage OR fault OR rubbing) AND (aeroengine OR "aero-engine" OR "gas turbine" OR compressor OR turbine)
\item mistuning AND (identification OR detection OR "tip timing" OR measurement) AND (blade OR bladed OR blisk)
\item (flutter OR "non-synchronous vibration" OR "rotating stall") AND (detection OR monitoring OR "tip timing" OR measurement) AND (fan OR compressor OR blade)
\item blade AND crack AND (vibration OR modal OR frequency) AND (compressor OR turbine OR fan OR aeroengine OR "aero-engine") AND (detection OR diagnosis OR monitoring OR identification)
\item ("foreign object damage" OR "foreign object" OR "bird strike" OR "domestic object damage") AND blade AND (vibration OR detection OR monitoring)
\item ("engine health" OR "condition monitoring" OR "health monitoring" OR diagnostics) AND vibration AND (aeroengine OR "aero-engine" OR "aircraft engine" OR turbofan OR "gas turbine engine")
\item (blade OR "tip timing") AND ("deep learning" OR "machine learning" OR "neural network" OR "physics-informed") AND (vibration OR "tip timing") AND (aeroengine OR "aero-engine" OR turbine OR compressor OR turbomachinery)
\item ("digital twin" OR "reduced-order model" OR "reduced order model" OR "model updating") AND (bladed OR blade OR blisk) AND (vibration OR "forced response" OR health)
\item (propeller OR "open rotor" OR "multirotor" OR "UAV rotor") AND ("condition monitoring" OR "fault detection" OR "fault diagnosis" OR damage OR imbalance) AND (vibration OR acoustic)
\item ("operational modal analysis" OR "modal identification" OR "strain gauge" OR telemetry OR "laser Doppler") AND (rotating blade OR "rotating blades" OR "bladed disk" OR blisk OR "rotating bladed")
\item ("tip clearance" OR "blade tip") AND (capacitive OR microwave OR "eddy current" OR optical OR magnetoresistive OR sensor) AND (turbine OR compressor OR engine)
\item ("forced response" OR "engine order" OR "Campbell diagram" OR "high cycle fatigue") AND (blade OR bladed OR blisk) AND (measurement OR monitoring OR identification OR experimental)
\item (acoustic OR "acoustic emission" OR microphone OR "sound pressure") AND blade AND (crack OR damage OR fault OR vibration) AND (compressor OR turbine OR fan OR aeroengine OR "aero-engine")
\item (review OR survey OR "state of the art") AND ("blade tip timing" OR "blade vibration" OR "blade health" OR "blade crack" OR "rotating blade" OR "blade fault")
\item (propeller OR "open rotor" OR "contra-rotating" OR turboprop OR eVTOL OR "electric propulsion") AND blade AND (vibration OR "tip timing" OR damage OR crack OR imbalance OR fault) AND (monitoring OR detection OR diagnosis OR measurement)
\item ("strain gauge" OR "strain gage" OR telemetry OR wireless OR "fiber Bragg" OR MEMS OR "surface acoustic wave") AND (rotating OR rotor) AND blade AND (engine OR turbine OR compressor OR fan)
\item (flutter OR "non-synchronous" OR "nonsynchronous" OR asynchronous) AND ("tip timing" OR casing OR "pressure transducer" OR microphone) AND (fan OR compressor OR blade)
\item (dataset OR benchmark OR "open test case" OR "open-source") AND ("tip timing" OR "bladed disk" OR blisk OR "fan blade" OR "rotor blade") AND vibration
\item (shaft OR "rotor vibration" OR "bearing vibration" OR "torsional vibration") AND blade AND (crack OR damage OR loss OR "blade-off" OR fault) AND (identification OR detection OR diagnosis OR signature)
\end{enumerate}

\subsection[\appendixname~\thesubsection]{Crossref}

\begin{enumerate}[labelwidth=1.6em,labelsep=2mm,leftmargin=!]
\item review blade tip timing
\item review blade vibration measurement turbomachinery
\item review aero-engine blade health monitoring
\item review aeroengine blade crack detection vibration
\item review mistuned bladed disk vibration
\item review aero-engine vibration fault diagnosis
\item review engine health management aircraft gas turbine
\item review fan blade flutter aeroelasticity
\item review non-contact blade vibration measurement
\item review tip clearance measurement aero-engine
\item review rotating blade fault diagnosis machine learning
\item review UAV propeller fault diagnosis
\item review digital twin aero-engine health
\item review rotor-stator rubbing aero-engine
\item review turbomachinery blade damage detection
\item survey aero-engine rotor blade vibration monitoring
\item review gas turbine blade failure monitoring
\item review prognostics aircraft engine deep learning
\item blade tip timing
\item blade tip timing aero-engine
\item blade tip timing undersampled reconstruction
\item blade tip timing crack detection
\item blade tip timing mistuning identification
\item blade tip timing asynchronous vibration
\item blade tip timing variable speed
\item casing vibration blade fault aero-engine
\item rotating blade crack vibration aero-engine
\item mistuned bladed disk forced response experiment
\item fan blade flutter measurement
\item non-synchronous vibration compressor blade
\item foreign object damage fan blade vibration
\item blade tip clearance sensor turbine
\item rotating blade vibration deep learning diagnosis
\item physics-informed neural network bladed disk
\item digital twin blade vibration aero-engine
\item blade casing rubbing aero-engine vibration signature
\item aero-engine rotor vibration monitoring
\item propeller fault detection UAV vibration
\item open rotor blade vibration
\item electric aircraft propeller health monitoring
\item high cycle fatigue compressor blade vibration
\item blade vibration acoustic monitoring compressor
\item strain gauge telemetry rotating blade
\end{enumerate}

\subsection[\appendixname~\thesubsection]{Google Scholar}

\begin{enumerate}[labelwidth=1.6em,labelsep=2mm,leftmargin=!]
\item review "blade tip timing" OR "blade vibration" aero-engine monitoring (from 2023)
\item "blade" fault diagnosis "casing vibration" OR "shaft vibration" aero-engine OR "gas turbine" (from 2024)
\item propeller OR "open rotor" blade fault OR damage detection vibration UAV OR "electric aircraft" (from 2024)
\end{enumerate}

\begin{adjustwidth}{-\extralength}{0cm}
\reftitle{References}

\end{adjustwidth}
\end{document}